\documentclass[a4paper,11pt]{article}
\pdfoutput=1
\usepackage{jheppub}
\usepackage[T1]{fontenc}
\usepackage{graphicx,amsmath,xspace,upgreek,xcolor,dsfont}
\usepackage{longtable}
\usepackage{appendix}

\newcommand{\D}{\ensuremath{\mathrm{d}}\xspace}
\newcommand{\expo}[1]{\ensuremath{\mathrm{e}^{#1}}}
\newcommand{\alphas}{\ensuremath{\alpha_\mathrm{s}}}

\newcommand{\muF}{\ensuremath{\mu_\mathrm{F}}}
\newcommand{\muR}{\ensuremath{\mu_\mathrm{R}}}
\newcommand{\TR}{\ensuremath{T_\mathrm{R}}}
\newcommand{\CA}{\ensuremath{C_\mathrm{A}}}
\newcommand{\CF}{\ensuremath{C_\mathrm{F}}}
\newcommand{\NC}{\ensuremath{N_\mathrm{C}}}
\newcommand{\NF}{\ensuremath{N_\mathrm{F}}}

\newcommand{\GeV}{\ensuremath{\mathrm{G}e\mathrm{V}}\xspace}
\newcommand{\TeV}{\ensuremath{\mathrm{T}e\mathrm{V}}\xspace}

\newcommand{\apollo}{A\scalebox{0.8}{POLLO}\xspace}
\newcommand{\ariadne}{A\scalebox{0.8}{RIADNE}\xspace}
\newcommand{\dire}{D\scalebox{0.8}{IRE}\xspace}
\newcommand{\herwig}{H\scalebox{0.8}{ERWIG}\xspace}
\newcommand{\hoppet}{H\scalebox{0.8}{OPPET}\xspace}
\newcommand{\panscales}{PanScales\xspace}
\newcommand{\pythia}{P\scalebox{0.8}{YTHIA}\xspace}
\newcommand{\rivet}{R\scalebox{0.8}{IVET}\xspace}
\newcommand{\vincia}{V\scalebox{0.8}{INCIA}\xspace}
\newcommand{\sherpa}{S\scalebox{0.8}{HERPA}\xspace}

\title{The \apollo parton shower for hadron collisions}

\author{Christian T.~Preuss}

\affiliation{Institut für Theoretische Teilchenphysik und Kosmologie, RWTH Aachen University,\\
  52056 Aachen, Germany}
\emailAdd{preuss@physik.rwth-aachen.de}

\abstract{
  An extension of the \apollo parton-shower algorithm in the \pythia multi-purpose Monte-Carlo event generator is presented.
  The new shower algorithm uses on-shell branching kinematics, which are formulated in a way that the transverse recoil is shared among a defined set of final-state particles, such as the QCD multipole or individual weak bosons.
  Using dedicated numerical tests, it is shown that this procedure yields formal consistency with analytic resummation of a set of global observables at next-to-leading logarithmic (NLL) accuracy in the limit of vanishing strong coupling.
  Two schemes for fixed-order corrections to the shower evolution are presented: matrix-element corrections for the first branching and CKKW-L multi-jet merging for -- in principle -- arbitrary multiplicities.
  The implementation of the \apollo initial-state shower in \pythia is validated through a series of numerical tests and a preliminary comparison to experimental data from LHC experiments is shown.
}

\begin{document} 
\maketitle
\flushbottom

\section{Introduction}
Parton-shower algorithms are used to model the evolution of fundamental particles participating in reactions at particle colliders from the high-energy regime of the hard scattering down to the hadronisation regime, where partons become confined in hadrons.
As such, they are central to the detailed predictions that multi-purpose Monte Carlo event generators such as \pythia \cite{Bierlich:2022pfr}, \herwig \cite{Bewick:2023tfi}, or \sherpa \cite{Sherpa:2024mfk} deliver.
Hard scattering reactions, on the one hand, are calculated up to a fixed order in perturbation theory, whereas parton showers describe the fractal pattern of subsequent braking radiation to all orders in the coupling constant.
Whenever multi-scale problems are addressed, the latter is inevitable.

While the precision of fixed-order calculations can be defined in terms of the coupling order at which the calculation is carried out, the situation has been more elusive for parton showers, where ambiguities have often been addressed with heuristic arguments.
With increasing experimental precision, the precision of parton-shower algorithms has moved towards the centre of attention over the past decade and dedicated efforts to relate the formulation of parton showers and the construction of (semi-)analytic resummation have begun \cite{Hoche:2017kst,Dasgupta:2018nvj,Bewick:2019rbu,Forshaw:2020wrq,Nagy:2020rmk}.
The precision of a resummed calculation can be defined through its logarithmic accuracy, but the same is not immediately true for parton showers, which do not abide by a stringent counting of logarithmic contributions and therefore include subleading-logarithmic effects.
A procedure to isolate next-to-leading logarithmic (NLL) contributions $\alphas^nL^n$ numerically in the limit of vanishing coupling, $\alphas \to 0$, with fixed product $\alphas L = \mathrm{const}$ has first been formulated in \cite{Dasgupta:2020fwr}.
These tests were applied to demonstrate agreement of a set of newly constructed showers with NLL resummation for a wide range of global event shapes in electron-positron annihilation in the small-coupling limit.
This has spurred a series of new developments for final-state parton showers \cite{Herren:2022jej,Preuss:2024vyu,Helliwell:2025krf,Holguin:2026trd} including mass effects \cite{Assi:2023rbu,vanBeekveld:2026wnj}, the extension of the new showers to hadron-hadron \cite{vanBeekveld:2022zhl,vanBeekveld:2022ukn,Hoche:2024dee} and lepton-hadron \cite{vanBeekveld:2023chs} collisions, inclusion of subleading-colour effects \cite{Hamilton:2020rcu} and spin-correlations \cite{Hamilton:2021dyz,Karlberg:2021kwr,Hoche:2025anb}, formulations of new NLO matching schemes \cite{Hamilton:2023dwb,vanBeekveld:2025lpz,Hoche:2025gsb,Caletti:2026hqs}, and higher-logarithmic corrections \cite{vanBeekveld:2024wws,vanBeekveld:2024qxs,vanBeekveld:2026klt}.
Recently, also first steps towards NNLO matching in $e^+e^- \to q\bar{q}$ with logarithmically accurate parton showers have been taken \cite{Campbell:2026aqe,vanBeekveld:2026vbp,Konig:2026lwl}.

Among these efforts is the \apollo project \cite{Preuss:2024vyu}.
Originally intended to incorporate exact kinematics with global transverse recoil in final-state dipole-antenna showers, it will here be extended to processes with two initial-state hadrons.
In this case, radiation from initial-state partons will be modeled in the backwards-evolution picture \cite{Sjostrand:1985xi}, in which initial-state partons are evolved ``backwards'' from the hard scattering towards larger fractions of the hadron momentum.
In contrast to the original formulation, the shower evolution is split into terms arising from scalar QCD and spin-dependent corrections, following the ideas presented in \cite{Campbell:2025lrs}.
This treatment allows for greater flexibility concerning the form of the spin-dependent corrections and their associated choice of recoil scheme.
Moreover, this split allows to revisit the formulation of matrix-element corrections, which can then be expressed as process- and spin-dependent corrections.
As will be discussed in detail below, the default choice of spin-dependent correction terms mirrors the form of evolution kernels implemented in the ``simple shower'' algorithm in \pythia \cite{Sjostrand:2004ef}, while, at this order in perturbation theory, the scalar dipole functions are identical to the soft eikonals used in \vincia \cite{Brooks:2020upa}.

This work is structured as follows.
Section \ref{sec:evolution} contains the description of the initial- and final-state shower evolution in \apollo as well as a brief review of its interleaving with multi-parton interactions in \pythia.
Matrix-element corrections for the first branching and a dedicated implementation of multi-jet merging for the new shower algorithm are presented in section \ref{sec:mecsAndMerging}.
The numerical implementation in \pythia is validated in section \ref{sec:validation}, before a preliminary comparison to LHC measurements is presented in section \ref{sec:applications}.
An outlook on future work is given in section \ref{sec:conclusions}.

\section{Spacelike and timelike parton evolution}
\label{sec:evolution}
The shower evolution in \pythia pursues as a fully interleaved sequence of final-state radiation (FSR), initial-state radiation (ISR), and multi-parton interactions (MPI) \cite{Sjostrand:2004ef},
\begin{equation}
\begin{split}
  \frac{\D \mathcal{P}}{\D t} &= \left(\frac{\D \mathcal{P}_\mathrm{FSR}}{\D t} + \frac{\D \mathcal{P}_\mathrm{ISR}}{\D t} + \frac{\D \mathcal{P}_\mathrm{MPI}}{\D t}\right) \\
  &\quad \times \exp\left\{-\int\limits^{t_\mathrm{max}}_t\, \left(\frac{\D \mathcal{P}_\mathrm{FSR}}{\D t'} + \frac{\D \mathcal{P}_\mathrm{ISR}}{\D t'} + \frac{\D \mathcal{P}_\mathrm{MPI}}{\D t'}\right)\, \D t'\right\}\,.
\end{split}
\end{equation}
That is, at each step of the evolution cascade, final-state branchings, initial-state branchings, and the production of a new multi-parton interaction compete.
Essential to this approach is that all three algorithms evolve in a notion of transverse momentum, so that an overall decreasing scale evolution is obtained.
While in principle other evolution variables may be chosen, e.g., to improve consistency with resummed calculations by taking the angular ordering of emissions into account \cite{Dasgupta:2020fwr,vanBeekveld:2022zhl,vanBeekveld:2022ukn}, this would spoil this underlying idea.
In order to retain a natural interleaving with MPIs, a cornerstone of the internal shower algorithms in \pythia \cite{Sjostrand:2004ef}, only transverse-momentum ordering will therefore be considered here.

Below, the construction of the ISR and FSR shower will be discussed, with ISR in section \ref{subsec:ISR}, followed by FSR in section \ref{subsec:FSR}.
Common to both ISR and FSR is that branching kernels are derived from scalar dipole functions $S_{ij}$ with spin-dependent corrections $C_{ij}$, following the arguments presented in \cite{Campbell:2025lrs},
\begin{equation}
  P_{ij}(p_i,p_j;p_k) = S_{ij}(p_i,p_j;p_k,n) + C_{ij}(p_i,p_j;n) \,.
\end{equation}
Here, the scalar part is only relevant for gluon emissions and, at leading order in the strong coupling, is identical to the soft eikonal.
This motivates to apply the CMW correction \cite{Catani:1990rr} as an explicit correction to that part only,
\begin{equation}
  \alphas^{\mathrm{CMW}}S_{ij}(p_i,p_j;p_k,n) = \alphas^{\overline{\mathrm{MS}}}\left(1 + \frac{\alphas^{\overline{\mathrm{MS}}}}{2\uppi}K_\mathrm{CMW}\right)S_{ij}(p_i,p_j;p_k,n) \,,
\end{equation}
with the ``CMW factor'',
\begin{equation}
  K_\mathrm{CMW} = \CA\left(\frac{67}{18}-\frac{\uppi^2}{6}\right) - \frac{10}{9}\TR\NF\,.
\end{equation}
The spin-dependent corrections $C_{ij}$ retain the $\overline{\mathrm{MS}}$ coupling, as they represent the purely collinear corrections that are power suppressed in the soft limit.

\subsection{Initial-state radiation}
\label{subsec:ISR}
The starting point for the discussion of initial-state radiation in \apollo will be the \pythia simple shower.
In contrast to most modern parton showers, the default \pythia shower has not resorted to dipole-like kinematics for initial-state evolution, with a ``dipole-recoil'' option becoming available only much later \cite{Cabouat:2017rzi}.
Motivated by arguments arising from the resummation of the transverse-momentum spectrum of the $Z$-boson in hadronic collisions \cite{Dokshitzer:1978hw}, the \pythia initial-state shower by default instead balances the transverse momentum generated by initial-state branchings against the entire final state \cite{Sjostrand:1985xi,Sjostrand:2004ef}.
In the notation of the simple shower, an initial-state parton $b$ backwards evolving into an initial-state parton $a$ while emitting a parton $c$ into the final state is denoted as $a \to b + c$, owing to the forward-evolution picture of the same branching.
Denoting the other initial-state parton not participating in the branching by $r$, the post-branching momenta are constructed in the rest frame of the $a+r$ system as \cite{Bierlich:2022pfr}
\begin{equation}
  \begin{split}
    p_{a,r}^\mu &= \frac{m_{ar}}{2}\left(1,0,0,\pm 1\right)\,,\\
    p_c^\mu &= \left(\frac{m_{ar}}{2}(1-z), -\vert\vec{p}_\perp\vert\cos\phi, -\vert\vec{p}_\perp\vert\sin\phi, \frac{m_{ar}}{2}\left(1-z-\frac{2Q^2}{m_{ar}^2}\right)\right)
  \end{split}
  \label{eq:pythiaISRkin}
\end{equation}
with the spacelike virtuality $-Q^2 = m_b^2 = -s_{ac}$ and the invariant mass of the post-branching initial-state momenta,
\begin{equation}
  m_{ar}^2 = (p_a+p_r)^2 = 2p_ap_r \equiv s_{ar}\,,
\end{equation}
which is related to the momentum fraction $z$ by
\begin{equation}
  z = \frac{m_{br}^2}{m_{ar}^2} \,.
\end{equation}
The transverse component of $p_c^\mu$ in eq.~\eqref{eq:pythiaISRkin} is balanced against the entire final state through a subsequent sequence of boosts and rotations \cite{Sjostrand:2004ef}.
Its modulus follows from on-shellness of the emitted particle $c$ as
\begin{equation}
  \vert\vec{p}_\perp\vert^2 = (1-z)Q^2 - z\frac{Q^4}{m_{br}^2}\,,
\end{equation}
which immediately motivates the choice of $t = (1-z)Q^2 \geq \vert\vec{p}_\perp\vert^2$ as evolution variable.

In the following, it will be useful to rewrite the post-branching kinematics of eq.~\eqref{eq:pythiaISRkin} in covariant form,
\begin{equation}
  \begin{split}
    p_a^\mu &= \frac{1}{z}\tilde{p}_b^\mu\,,\\
    p_c^\mu &= \left(\frac{1-z}{z}-\frac{Q^2}{m_{br}^2}\right)\tilde{p}_b^\mu + z \frac{Q^2}{m_{br}^2}\tilde{p}_r^\mu - p_\perp^\mu\,,
  \end{split}
  \label{eq:pythiaISRkinCovariant}
\end{equation}
where $\tilde{p}_b^\mu$ and $\tilde{p}_r^\mu$ denote the pre-branching momenta of the two initial-state partons.
Introducing the notation $\tilde{K}^\mu$ for the four-momentum of the pre-branching system and $K^\mu$ for the four-momentum of the post-branching system, energy-momentum conservation can be expressed as
\begin{equation}
    \tilde{K}^\mu = p_b^\mu + \tilde{p}_r^\mu = p_a^\mu + p_r^\mu - p_c^\mu = K^\mu\,.
\end{equation}
This allows to rewrite the branching kinematics in eq.~\eqref{eq:pythiaISRkinCovariant} in the more general form,
\begin{equation}
  \begin{split}
    p_i^\mu &= \frac{1}{z}\tilde{p}_{ij}^\mu \,,\\
    p_j^\mu &= a\tilde{p}_{ij}^\mu + b\tilde{K}^\mu + p_\perp^\mu \,,\\
    K^\mu &= \left(\frac{1-z}{z}-a\right)\tilde{p}_{ij}^\mu + (1-b)\tilde{K}^\mu - p_\perp^\mu\,,
  \end{split}
  \label{eq:apolloISRkin}
\end{equation}
where the pre-branching initial-state parton is now denoted by $\widetilde{ij}$ and the post-branching partons are denoted by $i$ and $j$, describing the (backward-evolution) branching $\tilde{ij}\to i+j$.
The parameters of eq.~\eqref{eq:apolloISRkin} are uniquely determined by collinear safety in the $i\parallel j$ limit and on-shellness of $p_j^\mu$ and $K^\mu$,
\begin{equation}
  \begin{split}
    a = \frac{(1-b)(1-z)}{z}-2b\kappa\,, \quad b = z\frac{s_{ij}}{2\tilde{p}_{ij}\tilde{K}}\,,\\
    p_\perp^2 = -2\tilde{p}_{ij}\tilde{K}(a+b\kappa)b\,,\quad \kappa = \frac{\tilde{K}^2}{2\tilde{p}_{ij}\tilde{K}} \,.
  \end{split}
\end{equation}
This form agrees with the ISR kinematics given in \cite{Herren:2022jej,Hoche:2024dee} and reduces to eq.~\eqref{eq:pythiaISRkinCovariant} and \eqref{eq:pythiaISRkin} in the case where $\tilde{K}^\mu$ denotes the full final state, i.e., for $\kappa = 1$.
The momentum fraction $z$ can be defined in terms of an auxiliary vector $n^\mu$ as \cite{Catani:1996vz}
\begin{equation}
  z = \frac{(p_i-p_j)n}{p_in}\,.
\end{equation}
Four-momentum conservation is manifest through
\begin{equation}
  \tilde{K}^\mu-\tilde{p}^\mu_{ij} = K^\mu+p^\mu_j-p^\mu_i\,,
\end{equation}
with $\tilde{p}_{ij}^\mu$ and $p_i^\mu$ in the initial state and all other momenta in the final state.
The construction of eq.~\eqref{eq:apolloISRkin} is valid for $\tilde{p}_{ij}^2 = p_i^2 = p_j^2 = 0$ and $K^2 = \tilde{K}^2 \geq 0$.
In the case of a time-like recoiling system, the transverse recoil is distributed through a boost among the particles comprising $\tilde{K}^\mu$, so that the $\tilde{K}^\mu+p_j^\mu$ system acquires no transverse momentum.
For a light-like recoiling system, such as a single massless parton, the same is obtained through rescaling.

Following the choice in the simple shower, the evolution variable in \apollo is chosen as
\begin{equation}
    t = (1-z)s_{ij} = b\frac{1-z}{z}2\tilde{p}_{ij}\tilde{K}\,.
\end{equation}
Coincidentally, this corresponds to the $i\parallel j$ collinear limit of the \ariadne transverse momentum, typically used in dipole-antenna-like shower algorithms \cite{Lonnblad:1992tz,Hoche:2015sya,Fischer:2016vfv,Brooks:2020upa}.
The same parametric form is used in \apollo's FSR evolution algorithm \cite{Preuss:2024vyu}, as will be discussed below.
In terms of the scaled virtuality $b$ and the momentum fraction $z$, the branching phase-space measure is given in four dimensions by
\begin{equation}
  \D\Phi_\mathrm{ISR} = \frac{2\tilde{p}_{ij}\tilde{K}}{16\uppi^2}\D b\, \frac{\D z}{z}\, \frac{\D \phi}{2\uppi} \,.
\end{equation}
The Jacobian for the change $b \to t$ reads
\begin{equation}
  \D b = \frac{z}{1-z}\frac{\D t}{2\tilde{p}_{ij}\tilde{K}}\,.
\end{equation}
For an initial-state branching $\widetilde{ij} \to i+j$ the differential branching probability is therefore given by
\begin{equation}
  \frac{\D\mathcal{P}_\mathrm{ISR}}{\D t} = \sum\limits_{i,j} \mathcal{C}_{ij}\,\frac{\alphas(t)}{2\uppi}\,\frac{x'f_i(x',t)}{xf_{\widetilde{ij}}(x,t)} \int\limits_{z_\text{min}}^{z_\text{max}}\frac{\D z}{1-z}\,\int\limits_{0}^{2\uppi}\frac{\D\phi}{2\uppi}\, P^{\mathrm{ISR}}_{ij}(t,z,\phi)
  \label{eq:evolISR}
\end{equation}
with $x = zx'$.
The physical range of $z$ is found to be
\begin{equation}
  z_\mathrm{min} = \frac{x}{x_\mathrm{max}}\,,\quad z_\mathrm{max} = \frac{1}{1 + \frac{1}{2}\left(\tau+\sqrt{\tau^2+4\kappa\tau}\right)}\,,\quad \tau = \frac{t}{2\tilde{p}_{ij}\tilde{K}}\,.
\end{equation}
where $x_\text{max}$ is the maximally available momentum fraction of the parton in the hadron.

For the implementation in the parton-shower evolution, the ISR scalar dipole function for the emisison of a parton $j$ in the dipole spanned by $i$ and $k$ is decomposed into terms enhanced in the $j\parallel i$ and $j\parallel k$ limits, using the auxiliary vector $n^\mu$,
\begin{equation}
  S^{\mathrm{ISR}}_{qg}(p_i,p_j;p_k) = S^{\mathrm{ISR}}_{gg}(p_i,p_j;p_k) = \frac{1}{s_{ij}}\frac{2s_{ik}(p_in)}{s_{jk}(p_in)+s_{ij}(p_kn)}z\,,
  \label{eq:scalarDipoleFunISR}
\end{equation}
Here, the factor $z$ is required to cancel the factor $x'/x$ in eq.~\eqref{eq:evolISR} that would otherwise be double counted.
The spin-dependent remainders reflect purely collinear branchings, including the ones where the initial-state particle type changes.
For simplicity, and in order to construct an algorithm as close as possible to the simple shower, these terms are chosen in analogy to the relevant DGLAP-functions,
\begin{align}
  C^{\mathrm{ISR}}_{qg}(p_i,p_j;p_k) &= \frac{1}{s_{ij}}(1-z)\,,\\
  C^{\mathrm{ISR}}_{gg}(p_i,p_j;p_k) &= \frac{1}{s_{ij}}\frac{2(1-z)(1+z^2)}{z}\,,\\
  C^{\mathrm{ISR}}_{gq}(p_i,p_j;p_k) &= \frac{1}{s_{ij}}\left(z^2+(1-z)^2\right)\,,\\
  C^{\mathrm{ISR}}_{q\bar{q}}(p_i,p_j;p_k) &= \frac{1}{s_{ij}}\frac{1+(1-z)^2}{z}\,.
\end{align}
Here, $z$ is taken to be identical to the parameter of the map in eq.~\eqref{eq:apolloISRkin}, although other choices are possible and may be motivated through kinematical arguments \cite{Hoche:2024dee}.
Similarly, these remainders may equally well be chosen based on antenna functions, cf.~\cite{Brooks:2020upa}, or to reflect non-singular terms of a squared matrix element of a given process, a point returned to in section \ref{subsec:mecs}.

\subsection{Final-state radiation}
\label{subsec:FSR}
Here, the FSR evolution algorithm of \cite{Preuss:2024vyu} is briefly reviewed, with emphasis on the changes with respect to the original implementation.
For final-state emissions $\widetilde{ij} \to i+j$, the arguments of the previous subsection can be used to construct kinematics in which the transverse recoil is absorbed by the entire \emph{initial state}.
As the post-branching incoming momenta have to be aligned with the beam axis, a subsequent boost of the entire system then distributes the transverse momentum across the final-state particles.
This construction leads to the following kinematics, as presented in \cite{Herren:2022jej}\footnote{Note the sign change of $\tilde{K}^\mu$ and $K^\mu$ with respect to \cite{Herren:2022jej,Preuss:2024vyu}, because $\tilde{K}^\mu$ is taken with $E_{\tilde{K}}>0$ to reflect the convention for initial-state momenta in \pythia.},
\begin{equation}
  \begin{split}
    p_i^\mu &= z \tilde{p}_{ij}^\mu\,,\\
    p_j^\mu &= a \tilde{p}_{ij}^\mu + b \tilde{K}^\mu + p_\perp^\mu\,,\\
    K^\mu &= -(1-z-a) \tilde{p}_{ij}^\mu + (1+b) \tilde{K}^\mu + p_\perp^\mu\,,
  \end{split}
  \label{eq:apolloFSRkinEmit}
\end{equation}
where $\tilde{K}$ absorbs the transverse recoil and $\tilde{p}_{ij}^\mu$ recoils purely longitudinally up to the boost which aligns $K^\mu$ with $\tilde{K}^\mu$.
This map respects four-momentum conservation in the form 
\begin{equation}
    \tilde{p}_{ij}^\mu - \tilde{K}^\mu = p_i^\mu + p_j^\mu - K^\mu \,.
\end{equation}
The momentum fraction $z$ can be chosen via an auxiliary vector $n^\mu$ as
\begin{equation}
    z = \frac{p_in}{(p_i+p_j)n} \,,
\end{equation}
with default choice $n^\mu = K^\mu - p_j^\mu$.
The parameters of the map are uniquely determined by collinear safety in the $i\parallel j$ limit and the on-shellness constraints $K^2 = \tilde{K}^2$ and $p_j^2 = 0$,
\begin{gather}
  a = (1+b)(1-z)-2b\kappa\,, \quad b = \frac{1}{z}\frac{s_{ij}}{2\tilde{p}_{ij}\tilde{K}}\,,\\
  p_\perp^2 = -(a+b\kappa)b\,2\tilde{p}_{ij}\tilde{K}\,, \quad \kappa = \frac{\tilde{K}^2}{2\tilde{p}_{ij}\tilde{K}}
\end{gather}
In terms of the scaled virtuality $b$ and the momentum fraction $z$, the branching phase space in four dimensions reads
\begin{equation}
    \D\Phi_\mathrm{FSR} = \frac{2\tilde{p}_{ij}\tilde{K}}{16\uppi^2}\D b\, z\D z\, \frac{\D \phi}{2\uppi} \,,
\end{equation}
For FSR evolution, the same evolution variable is chosen as for ISR, which in turn again reflects the collinear limit of the \ariadne transverse momentum,
\begin{equation}
  t = (1-z)s_{ij} \equiv bz(1-z)2\tilde{p}_{ij}\tilde{K}\,.
\end{equation}
The Jacobian for the change $b \to t$ then reads
\begin{equation}
  \D b = \frac{1}{z(1-z)}\frac{\D t}{2\tilde{p}_{ij}\tilde{K}}\,.
\end{equation}

The scalar part of the FSR branching kernels is constructed analogously to the ISR case and is given by
\begin{equation}
  S^{\mathrm{FSR}}_{qg}(p_i,p_j;p_k) = S^{\mathrm{FSR}}_{gg}(p_i,p_j;p_k) = \frac{1}{s_{ij}}\frac{2s_{ik}(p_in)}{s_{jk}(p_in)+s_{ij}(p_kn)}\,.
  \label{eq:scalarDipoleFunFSR}
\end{equation}
Similarly, the spin-dependent remainders are again given by the purely-collinear parts of the DGLAP splitting functions, corresponding to their spin-dependent parts,
\begin{align}
    C^{\mathrm{FSR}}_{qg}(p_i,p_j;p_k) &= \frac{1}{s_{ij}}(1-z)\,,\\
    C^{\mathrm{FSR}}_{gg}(p_i,p_j;p_k) &= \frac{1}{s_{ij}}z(1-z)\,,\\
    C^{\mathrm{FSR}}_{q\bar{q}}(p_i,p_j;p_k) &= \frac{1}{s_{ij}}\left(1-2z(1-z)\right)\,.
\end{align}
Again, other choices, such as antenna functions or infrared-finite matrix-element corrections, are possible and will be discussed in section \ref{sec:mecsAndMerging} below.

For initial-state branchings, the requirement that the post-branching initial-state parton be aligned with the beam axis significantly restricts the form of the branching kinematics.
This is not the case for final-state branchings, where the radiator may in principle acquire a transverse recoil through the branching.
For transverse-momentum-ordered showers, recoil schemes in which the radiator absorbs the transverse recoil locally have been shown to break consistency with NLL resummation \cite{Dasgupta:2018nvj,Dasgupta:2020fwr,Nagy:2020rmk,Herren:2022jej,Preuss:2024vyu,vanBeekveld:2022zhl,vanBeekveld:2022ukn,vanBeekveld:2023chs}.
This happens because subsequent gluon emissions alter the transverse momentum of previous gluons in the soft limit even when the emission appears at large rapidity separation.
This argument, however, only applies to the scalar radiation pattern in the soft limit, which leaves the freedom to choose a local transverse-recoil scheme for the (purely collinear) spin-dependent remainder terms \cite{Assi:2023rbu,Hoche:2024dee}, which only contribute inclusively at this level of accuracy.
A possible choice of a local transverse recoil with global longitudinal recoil is given by,
\begin{equation}
  \begin{split}
    p_i^\mu &= \left(\frac{\zeta}{\chi}-(1-\zeta)y\chi\kappa\right)\tilde{p}_{ij}^\mu + (1-\zeta)y\chi\tilde{K}^\mu + p_\perp^\mu\,, \\
    p_j^\mu &= \left(\frac{1-\zeta}{\chi}-\zeta y\chi\kappa\right)\tilde{p}_{ij}^\mu + \zeta y\chi\tilde{K}^\mu - p_\perp^\mu\,,
  \end{split}
  \label{eq:apolloFSRkinSplit}
\end{equation}
which bears resemblance with the construction of the kinematics used in the Frixione-Kunszt-Signer \cite{Frixione:1995ms,Frixione:2007vw} and Nagy-Soper \cite{Nagy:2007ty,Bevilacqua:2013iha,Robens:2013wga} subtraction schemes.
Here, four-momentum conservation is manifest as
\begin{equation}
  K^\mu = \tilde{K}^\mu+\tilde{p}_{ij}^\mu-p_i^\mu-p_j^\mu
\end{equation}
and the parameters read
\begin{gather}
  \chi = \frac{2}{1+y+\sqrt{(1-y)^2-4y\kappa}}\,, \qquad \zeta = \frac{\bar{z}(1-y)\chi(1-\chi y) - \chi^2 y\kappa}{(1-\chi y)^2 - \chi^2 y\kappa} \,,\\
  p_\perp^2 = -y\zeta(1-\zeta)\, 2\tilde{p}_{ij}\tilde{K}\,, \qquad \bar{z} = \frac{p_iK}{(p_i+p_j)K} \,, \qquad y = \frac{s_{ij}}{2\tilde{p}_{ij}\tilde{K}} \,.
\end{gather}
The phase-space measure is given by
\begin{equation}
  \D\Phi_{\mathrm{FSR}}^{\mathrm{local}} = \frac{2\tilde{p}_{ij}\tilde{K}}{16\pi^2}\,(1-y)\, \D y\, \D \bar{z}\, \frac{\D\phi}{2\pi}\,,
\end{equation}
and the Jacobian for the substitution $y \to t$, with $t = (1-\bar{z})s_{ij}$ reads,
\begin{equation}
  \D y = \frac{1}{1-\bar{z}}\frac{\D t}{2\tilde{p}_{ij}\tilde{K}}\,.
\end{equation}
In the original formulation of \apollo, this recoil scheme has only been used for $g\to q\bar{q}$ splittings, but will be chosen as the default recoil scheme for all purely-collinear final-state branchings here.
The differential branching probability for a final-state branching $\widetilde{ij} \to i+j$ therefore reads,
\begin{equation}
  \begin{split}
    \frac{\D\mathcal{P}_\mathrm{FSR}}{\D t} &= \sum\limits_{i,j} \mathcal{C}_{ij}\,\frac{\alphas(t)}{2\uppi}\,\int\limits_{z_\text{min}}^{z_\text{max}}\frac{\D z}{1-z}\,\int\limits_{0}^{2\uppi}\frac{\D\phi}{2\uppi}\, S^{\mathrm{FSR}}_{ij}(t,z,\phi) \\
    & + \sum\limits_{i,j} \mathcal{C}_{ij}\,\frac{\alphas(t)}{2\uppi}\,\int\limits_{\bar{z}_\text{min}}^{\bar{z}_\text{max}}\frac{\D \bar{z}}{1-\bar{z}}\,\int\limits_{0}^{2\uppi}\frac{\D\phi}{2\uppi}\, (1-y)\, C^{\mathrm{FSR}}_{ij}(t,\bar{z},\phi)\,.
  \end{split}
\end{equation}
If the FSR spin-dependent remainders are generated with global transverse recoil, the second line above receives the same phase-space measure as the first one.

\section{Fixed-order corrections}
\label{sec:mecsAndMerging}
Parton-shower algorithms are only reliable in regions of phase space where radiation is soft, collinear, or both.
In phase-space regions, where hard, well-separated partons are present, parton showers therefore do not describe radiative corrections accurately.
Leaving the possibility of next-to-leading-order matching aside for now, two approaches exist to correct the shower in the hard region: matrix-element corrections (MECs) and multi-jet merging.
The former corrects the first, or in some cases also subsequent \cite{Giele:2011cb,Fischer:2016vfv}, shower branchings to the full squared matrix element and has been a cornerstone of \pythia's simple-shower algorithm \cite{Bengtsson:1986hr,Bengtsson:1986et,Norrbin:2000uu}.
In multi-jet merging, on the other hand, a, in principle arbitrary, merging scale is introduced to separate the two phase-space regions, with matrix-element (fixed-order) calculations populating the region above the merging scale and parton showers the region below the merging scale \cite{Mrenna:2003if,Catani:2001cc,Lonnblad:2001iq,Lonnblad:2011xx}.
Both approaches may also be combined to define a merging scheme without merging scale, in which higher-multiplicity fixed-order calculations are used only for those phase-space regions which are unreachable by a strongly-ordered parton shower \cite{Fischer:2017yja}.
Here, both matrix-element corrections for the first branching and a dedicated implementation of the CKKW-L merging scheme in \apollo will be discussed in sections \ref{subsec:mecs} and \ref{subsec:merging}, respectively.

\subsection{Matrix-element corrections}
\label{subsec:mecs}
Matrix-element corrections offer a particularly simple approach to correct the first branching to the full matrix element.
For a branching $\tilde{ij}\to i+j$ generated with density $P_{ij}$, the acceptance probability is reweighted by some weight $w^{\mathrm{MEC}}_{ij}$, so that schematically,
\begin{equation}
  \sum\limits_{i,j} w^{\mathrm{MEC}}_{ij}\, P_{ij}(t,z,\phi)\, \vert\mathcal{M}_n(\ldots, \tilde{ij}, \ldots)\vert^2 = \vert\mathcal{M}_{n+1}(\ldots, i, j, \ldots)\vert^2 \,.
  \label{eq:mecDef}
\end{equation}
In practice, the weight $w^{\mathrm{MEC}}_{ij}$ is often chosen as\footnote{Sector showers \cite{Lopez-Villarejo:2011pwr,Brooks:2020upa} are an exception here, because, at least for gluon emissions at leading colour, the MEC weight can be chosen simply as the ratio of the post-branching squared matrix element to the pre-branching squared matrix element.},
\begin{equation}
  w_{ij}^{\mathrm{MEC}} = \frac{\vert\mathcal{M}_{n+1}(\ldots,i,j,\ldots\vert^2}{\sum\limits_{i,j} P_{ij}(t,z,\phi)\, \vert\mathcal{M}_n(\ldots,\tilde{ij},\ldots)\vert^2}\,,
  \label{eq:mecWeight}
\end{equation}
because it straightforwardly obeys eq.~\eqref{eq:mecDef}.

Here, an alternative approach based on the decomposition of branching kernels into terms arising from scalar QCD and spin-dependent remainders will be derived.
In scalar QCD at leading colour\footnote{In principle, the same would be true at full colour, but this introduces negative corrections due to negative colour correlators and will not be further considered here.}, the sum of scalar dipole functions $S_{ij}^{\mathrm{ISR}}$ and $S_{ij}^{\mathrm{FSR}}$, defined in eqs.~\eqref{eq:scalarDipoleFunISR} and \eqref{eq:scalarDipoleFunFSR}, respectively, reproduces any squared matrix element $\tilde{q}\bar{\tilde{q}} \to X+g$ exactly by construction, where $X$ denotes an arbitrary colour-singlet particle.
The same is true for the scalar part of $gg\to X+g$, as the three-gluon vertex can be decomposed into scalar and spin-dependent terms as described in \cite{Campbell:2025lrs}.
This motivates to treat scalar branchings as exact in the first branching, so that scalar branching kernels acquire no MEC.
Corrections are then localised exclusively in the spin-dependent remainder terms $C_{ij}$, which are corrected to the respective term of the squared matrix element.
For processes which do not correspond to gluon emissions from scalar radiators, the MEC is fully contained in $C_{ij}$ and the MEC is identical to the one in eq.~\eqref{eq:mecWeight}.
It is worth highlighting that this approach requires using the same branching kinematics for scalar and remainder branching kernels.
As will be described below, this is not a limiting factor here, as this approach is presently only implemented for colour-singlet production in hadron collisions and colour-singlet decays.
In the former case, only ISR branchings contribute, for which the same branching kinematics are used.
In the latter case, a consistent MEC requires the use of the global transverse recoil for all first branchings.

The approach for first-branching MECs is implemented for the same hadron-collider processes for which the simple shower in \pythia would receive a MEC, namely $q\bar{q}\to V$, $gg\to H$ in the heavy-top limit, and $b\bar{b}\to H$ with non-vanishing $b$-quark Yukawa coupling \cite{Miu:1998ju,Sjostrand:2001yu}.
The corrections of the spin-dependent remainders are calculated from the ratio of the full post-branching squared matrix element to the squared pre-branching matrix-element by subtracting the scalar radiation pattern and ordering the remainder terms into pieces enhanced in a certain $i\parallel j$ collinear limit without taking any kinematical limit.
Finite corrections are distributed democratically across all branching kernels $C_{ij}$.
Specifically, the following matrix-element-corrected remainders are implemented for vector-boson production $q\bar{q}\to V$,
\begin{align}
  C_{qg,V}^{\mathrm{ISR}}(p_i,p_j;p_k) &= \frac{1}{s_{ij}}\frac{s_{jk}}{s_{ik}}\,, \\
  C_{gq,V}^{\mathrm{ISR}}(p_i,p_j;p_k) &= \frac{1}{s_{ij}}\frac{s_{ik}^2 + s_{ij}^2 - 2m_V^2 s_{jk}}{s_{ik}^2}\,.
\end{align}
For the Yukawa-induced $b\bar{b}\to H$ process, the branching kernels for spin-dependent remainders are given by,
\begin{align}
  C_{qg,Y}^{\mathrm{ISR}}(p_i,p_j;p_k) &= C_{qg}^{\mathrm{ISR}}(p_i,p_j;p_k) = \frac{1}{s_{ij}}\frac{s_{ij}+s_{jk}}{s_{ik}}\, \\
  C_{gq,Y}^{\mathrm{ISR}}(p_i,p_j;p_k) &= \frac{1}{s_{ij}}\frac{m_H^4 + s_{jk}^2}{s_{ik}^2}\,.
\end{align}
Finally, for gluon-fusion Higgs production in the heavy-top limit, the corresponding branching kernels read,
\begin{align}
  C_{gg,H}^{\mathrm{ISR}}(p_i,p_j;p_k) &= \frac{1}{s_{ij}}\frac{(s_{ij} + s_{jk})(s_{ik} + m_H^2)^2 + s_{jk}^3}{m_H^2s_{ik}^2}\, \\
  C_{qq,H}^{\mathrm{ISR}}(p_i,p_j;p_k) &= \frac{1}{s_{ij}}\frac{s_{ik}^2 + s_{jk}^2}{m_H^2s_{ik}}\,.
\end{align}
In all cases, incoming quarks are treated as massless.
It is straightforward to verify that the sum of branching kernels, including the scalar radiator functions, reproduces the full squared matrix element of the first emission in all cases.

\subsection{Multi-jet merging}
\label{subsec:merging}
In the CKKW-L algorithm, multiple higher-multiplicity fixed-order event samples are combined into a single inclusive event sample.
To this end, an exclusive event sample is first generated for each multiplicity starting from the inclusive sample, so that, subsequently, the multiplicities can be safely combined.
This is done by first imposing a ``merging scale'', which dissects the phase space into regions populated by the parton-shower algorithm and regions populated by higher-multiplicity fixed-order events.
Then, each multi-parton configuration above the merging scale is reweighted by the appropriate no-branching probabilities, strong-coupling ratios, and PDF ratios, as they would have been generated by the parton-shower algorithm at hand.
In the CKKW-L scheme, the no-branching probabilities are generated by the shower algorithm itself at runtime, based on a probabilistic selection of ``shower histories'', i.e., branching sequences with which a certain multi-parton configuration can be obtained through shower evolution.
As such, the correct generation and assignment of all possible shower histories constitutes the most difficult and error-prone part of the CKKW-L algorithm.

A well-validated implementation of the CKKW-L algorithm, including a versatile shower-history class, has existed for the simple shower in \pythia for a long time \cite{Lonnblad:2011xx}.
It has been the direct basis for the merging algorithms in \dire \cite{Hoche:2015sya} and \vincia's global antenna shower \cite{Fischer:2016vfv,Fischer:2017yja}, provided the framework in which the sector merging with \vincia's sector showers has been implemented \cite{Brooks:2020mab}, and has been used in the context of matching to reduce the amount of negative weights in MC@NLO-like matching \cite{Frederix:2020trv} and to formulate a conceptual N3LO matching scheme \cite{Prestel:2021vww}.
The CKKW-L algorithm to merge samples with up to $N$ additional jets, $N\in\mathds{N}$ as implemented in \pythia can be summarised as follows \cite{Lonnblad:2011xx}:
\begin{enumerate}
\item Generate an $n$-parton configuration with $n\leq N$. \label{it:ckkwl1}
  \begin{itemize}
  \item If $n>0$, check if the configuration is above the merging scale. Start over from \ref{it:ckkwl1} if it is not.
  \item Generate all possible sequences of states $\{S_l, S_{l+1}, \ldots, S_n\}$ with corresponding scales $\{t_l, t_{l+1},\ldots, t_n\}$, with $0\leq l \leq n$, corresponding to inverting the parton-shower algorithm.
    Pick unordered sequences with $t_i < t_{i+1}$ for some $i$ only if no ordered sequence exists.
    Pick incomplete histories with $l > 0$ only when no complete history exists.
  \item Pick one sequence probabilistically according to the product of the corresponding branching probabilities.
  \end{itemize}
\item For each $i$ with $l \leq i < n$, perform a trial shower starting from the scale $t_l$. \label{it:ckkwl2}
  \begin{itemize}
  \item If the trial scale $t_\mathrm{trial}$ is above the scale of the next node, $t_\mathrm{trial} > t_{i+1}$, veto the event and start from \ref{it:ckkwl1}.
  \item Calculate strong-coupling and PDF weights for the state $S_i$.
  \end{itemize}
\item Start the shower from state $S_n$ at scale $t_n$.
  \begin{itemize}
  \item If $n<N$ and the first shower branching generates a scale $t_{n+1} > t_\mathrm{MS}$, veto the event and start over from \ref{it:ckkwl1}.
  \item If an MPI was generated, keep the MPI and continue the evolution without further vetoes.
  \item If $n=N$, run the shower without further vetoes.
  \end{itemize}
\item If the event was not vetoed, multiply the event weight by the product of all PDF and strong-coupling weights.
\end{enumerate}

To adapt the CKKW-L algorithm in \pythia to the \apollo shower, two changes with respect to the default version are required.
Firstly, each parton pair may correspond to one or two clustering histories, due to the split of each branching kernel into scalar and spin-dependent terms.
Secondly, the CMW factor is applied as an explicit factor for scalar branchings only, which needs to be reflected when calculating the product of branching probabilities to pick a shower history.
Beyond these changes, which affect the general CKKW-L framework, the shower has to provide the appropriate inverse construction of shower branchings, define shower variables and scales for a given multi-parton configuration, assign a probability to each proposed shower inversion step, and provide a full trial-shower framework.
This information is shower-specific and can be provided by means of methods supplied as virtual methods in the base class of the ISR and FSR shower classes in \pythia.
The inverse kinematics required for constructing the shower histories are given in appendix \ref{sec:inverseKin}.
Both, the general changes to the merging framework in \pythia and the merging-specific methods in the \apollo shower have been implemented in \pythia and will be validated below.

\section{Validation}
\label{sec:validation}
The implementation of the new shower algorithm is tested in multiple stages.
In section \ref{subsec:fixedOrderRecoilTests}, the impact of secondary gluon-emissions on primary branchings is studied in the soft limit, before testing the logarithmic accuracy of the shower algorithm for a set of continuously global observables in the Drell-Yan and gluon-fusion Higgs production processes in section \ref{subsec:NLLTests}.
These two sets of tests mostly follow the strategy outlined in \cite{Dasgupta:2018nvj,Dasgupta:2020fwr,vanBeekveld:2022zhl,vanBeekveld:2022ukn}.
Parton-level tests are presented in sections \ref{subsec:comparisonPythia} and \ref{subsec:mergingTests}, where \apollo is compared to the default simple shower in \pythia and the CKKW-L merging scheme in \apollo is validated, respectively.

\subsection{Second-order recoil tests}
\label{subsec:fixedOrderRecoilTests}
An essential part of achieving higher logarithmic accuracy in parton-shower algorithms is that gluon emissions leave the transverse direction of previous branchings unaltered in the soft limit \cite{Dasgupta:2018nvj,Dasgupta:2020fwr}.
While this alone does not establish a certain formal logarithmic accuracy of the parton shower, which is an observable-dependent statement, it is a useful tool to study the effect of recoil schemes in parton showers.

In the following, the effect of a second gluon emission on a previous gluon emission is studied in the $q\bar{q}\to Z$ process under the assumption that both emissions appear on the primary Lund plane, i.e., are branchings off the initial-state $q$ or $\bar{q}$.
To this end, two emissions are generated simultaneously with definite Lund-plane coordinates $(p_{\perp,1},y_1,\phi_1)$ and $(p_{\perp,2},y_2,\phi_2)$ using a generalisation of the ISR kinematics in eq.~\eqref{eq:apolloISRkin},
\begin{equation}
  \begin{split}
    p^\mu &= \frac{1}{z}\tilde{p}^\mu\,,\\
    p_1^\mu &= (n_{+,1} - n_{-,1})\tilde{p}^\mu + n_{-,1}\tilde{K}^\mu + p_{\perp,1}n_{\perp,1}^\mu\,,\\
    p_2^\mu &= (n_{+,2} - n_{-,2})\tilde{p}^\mu + n_{-,2}\tilde{K}^\mu + p_{\perp,2}n_{\perp,2}^\mu\,,\\
    K^\mu &= \left(\frac{1-z}{z} - n_{+} + n_{-}\right)\tilde{p}^\mu + \left(1-n_{-}\right)\tilde{K}^\mu - p_{\perp,1}n_{\perp,1}^\mu - p_{\perp,2}n_{\perp,2}^\mu\,,
  \end{split}
\end{equation}
with a parametrisation of the forward- and backward-lightcone components of the emissions,
\begin{equation}
  n_{\pm,i} = \frac{p_{\perp,i}}{\sqrt{2\tilde{p}\tilde{K}}}\expo{\pm y_i} \,, i \in \{1,2\} \,,\quad n_{\pm} = n_{\pm,1} + n_{\pm,2} \,,
\end{equation}
and the normalised transverse vector in the $\tilde{K}^\mu$ rest frame,
\begin{equation}
  n_{\perp,i}^\mu = (0,\cos\phi_i,\sin\phi_i,0) \,, i\in\{1,2\}\,.
\end{equation}
Here, $\tilde{p}^\mu$ is the momentum of either the initial-state quark or antiquark and $\tilde{K}^\mu$ is the momentum of the final-state $Z$-boson.
Its changed momentum fraction is given by
\begin{equation}
  z = \frac{1-n_{-}}{1+n_{+}}\,.
\end{equation}
Subsequently, all shower histories on the primary Lund plane are inverted, using the exact inverse branching kinematics of appendix~\ref{sec:inverseKin}.
The impact of the secondary gluon emission on the transverse momentum of the first is then assessed by comparing the Lund-plane transverse momentum $p_{\perp,1}$ before the shower inversion to that after the inversion, $\tilde{p}_{\perp,1}$.
As the inverse kinematics are exact, this is equivalent to generating the branchings subsequently using the shower kinematics, as done in \cite{Dasgupta:2018nvj,Dasgupta:2020fwr,vanBeekveld:2023chs,Helliwell:2025krf}.

\begin{figure}[t]
  \centering
  \includegraphics[width=0.49\textwidth]{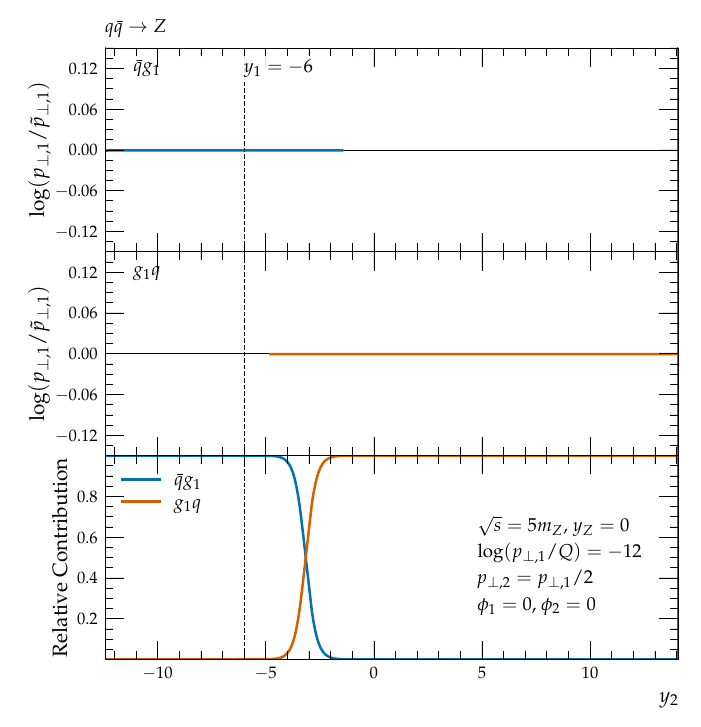}
  \includegraphics[width=0.49\textwidth]{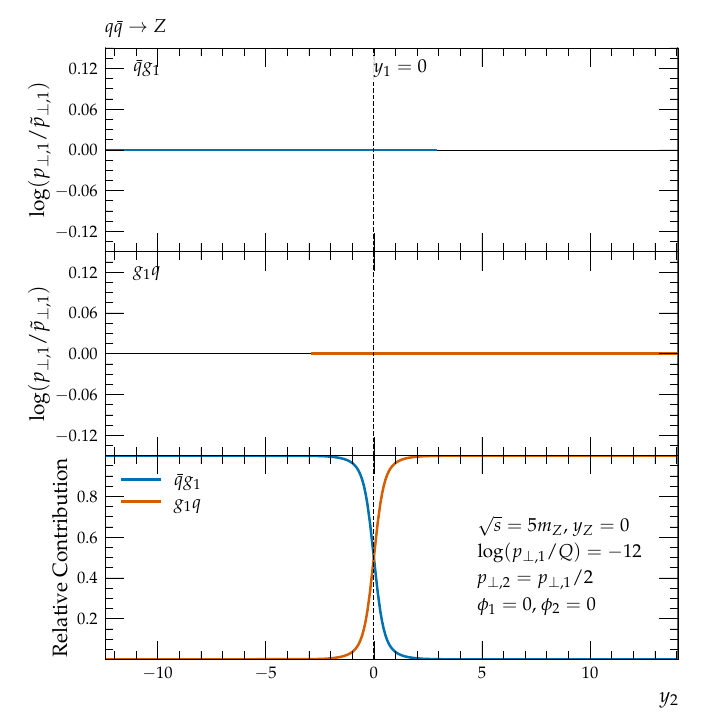}
  \caption{Fixed-order recoil tests in Drell-Yan $q\bar{q}\to Z$ production for $y_Z = 0$ with $\log(p_{\perp,1}/Q) = -12$ and $p_{\perp,2} = p_{\perp,1}/2$.
    The first emission is emitted at rapidity $y_1 = -6$ (left) or $y_1 = 0$ (right).}
  \label{fig:fixedOrderTestDY}
\end{figure}

Fig.~\ref{fig:fixedOrderTestDY} shows the impact of the second gluon emission on the transverse momentum of the previous gluon emission in the Lund plane.
Events are generated with fixed $m_Z = 91.1876~\GeV$, $\sqrt{s} = 5m_Z$, and $y_Z = 0$.
The momentum of the anti-quark is taken to be with negative rapidity, while that of the quark has positive rapidity.
The two gluons are generated with
\begin{equation*}
  \log(p_{\perp,1}/Q) = -12\,,\quad p_{\perp,2} = p_{\perp,1}\,,\quad \text{and}\quad \phi_1 = \phi_2 = 0\,.
\end{equation*}
The tests are shown for two values of $y_1$, studying a central emission at $y_1 = 0$ and a backward emission at $y_1 = -6$.
The same test with $y = 6$ yields equivalent results and is not shown here.
With the rapidity of the first gluon branching fixed, a scan is performed over the rapidity of the secondary gluon, $y_2$.

The three panels in the two plots of fig.~\ref{fig:fixedOrderTestDY} show the ratio $\log(p_{\perp,1}/\tilde{p}_{\perp,1})$ for branchings from the anti-quark and the quark separately as well as the relative contribution of the respective scalar branching kernel at the given rapidity.
Branchings from the gluons are not considered, as these would happen on the secondary Lund plane.
It is evident that the effect of secondary gluon emission on the transverse momentum of the primary gluon is negligible in the soft limit considered here.

\subsection{Logarithmic accuracy for global observables}
\label{subsec:NLLTests}
After the improved recoil treatment of \apollo has been verified for the second branching, this section will turn to the all-orders resummation structure of the shower.
Different to the previous fixed-order test, this procedure is observable-dependent and requires a reference result against which the shower can be tested.
Here, the tests will be limited to continuously global observables, i.e., those observables which have the same power-law scaling with the transverse momentum of the emission for each leg.
For colour-singlet production at a hadron collider, $pp\to X$, where $X$ denotes the final-state colours singlet, e.g., a lepton pair or a Higgs boson, this class of observables can be parametrised by $a$ and $b_\ell$, which determine their scaling behaviour with the transverse momentum $p_\mathrm{T}$ and rapidity $y$,
\begin{equation}
  V = \left(\frac{p_\mathrm{T}}{Q}\right)^a e^{-b_\ell\vert y-y_X\vert}\,,
  \label{eq:obsCAESAR}
\end{equation}
where $y_X$ denotes the rapidity of the final-state colour-singlet system.
For this class of observables, the cumulative distribution, i.e., the cross section integrated over the region where the observable is smaller than some cut $v$, $V<v$, can be written as
\begin{equation}
  \Sigma_\mathrm{NLL}(v) = \mathcal{L}(x_1,x_2,Q^2,v)\,\mathcal{F}(v)\,\expo{-Lg_1(\alphas L) - g_2(\alphas L)} \,,
  \label{eq:cumulantNLL}
\end{equation}
where $L \equiv -\log(v)$, $g_1$ and $g_2$ denote the LL and NLL radiator functions, and $\mathcal{F}$ is the multiple-emission function \cite{Banfi:2004yd}.
The parton luminosity ratio multiplying the expression in eq.~\eqref{eq:cumulantNLL},
\begin{equation}
  \mathcal{L} = \frac{f_1(x_1,v^{\frac{2}{a+b}}\muF^2)}{f_1(x_1,\muF^2)}\frac{f_2(x_2,v^{\frac{2}{a+b}}\muF^2)}{f_2(x_2,\muF^2)}\,
\end{equation}
takes into account that the hard initial-state leg evolves from a scale $\muF$ to a scale $v^{\frac{1}{a+b}}\muF$.
Both the multiple-emission function $\mathcal{F}$ and the luminosity ratio $\mathcal{L}$ first contribute at NLL and may therefore attributed to the function $g_2$.
Here, the notation of \cite{Banfi:2004yd} is followed, in which these multiply the NLL Sudakov function.
For all observables considered here, the radiator functions $g_1$ and $g_2$ have the well-known form, including the case of $b=0$ \cite{Banfi:2004yd}.

Even a parton shower with formal NLL accuracy generates in principle arbitrary uncontrolled terms of order $\alphas^n L^{n-1}$ and beyond, so that a meaningful comparison of the shower-generated cumulant $\Sigma_\mathrm{PS}$ and the NLL cumulant $\Sigma_\mathrm{NLL}$ requires the extraction of the LL and NLL terms,
\begin{equation}
  \lim_{\alphas \to 0} \frac{\Sigma_\mathrm{PS}(v)}{\Sigma_\mathrm{NLL}(v)}\Bigg\vert_{\alphas L = \mathrm{const}} \,.
  \label{eq:ratioNLL}
\end{equation}
At sufficiently small strong coupling, the ratio in eq.~\eqref{eq:ratioNLL} scales linearly in $\alphas$, so that the limit $\alphas \to 0$ can be taken numerically by extrapolating a series of ratios taken at successively smaller values of $\alphas$ while retaining $\alphas L = \mathrm{const}$ \cite{Dasgupta:2020fwr}.
In order to keep $\alphas L$ fixed in the tests, the parton-shower cutoff has to be taken to asymptotically small values, well outside the typical range of $\mathcal{O}(1~\GeV)$.
For instance, at $\alphas = 0.002$, the shower cutoff is taken to scales $t_\mathrm{c} \sim 10^{-300}~\GeV^2$.
Obtaining sensible shower results in this regime requires a numerically stable evaluation of four momenta, angles, rapidities, dot products, and Lorentz boosts, which is not feasible in \pythia, see e.g.~\cite{Bierlich:2026kud} for a recent discussion on numerical limitations related to the latter in conventional event generators.
These tests are therefore performed in a dedicated standalone python framework, based on the one developed in the scope of \cite{Herren:2022jej} and previously applied in \cite{Preuss:2024vyu,Hoche:2025anb}, suitably extended to initial-state radiation.
The implementation of the \apollo shower in python has been cross checked against its \pythia implementation at $\alphas(m_Z) = 0.118$, finding excellent agreement for the observables considered in the NLL tests below.

The tests largely follow the setup of \cite{vanBeekveld:2022ukn}, however with some modifications.
Within the scope of this work, the main objective of these tests is to establish whether recoil effects of the shower do not interfere with the all-orders structure assumed in the resummation.
The tests are therefore limited to the leading-colour limit with $2\CF = \NC$, which is reflected in both the shower algorithm and the NLL reference calculation.
A complication compared to the tests of the final-state shower algorithm performed in \cite{Preuss:2024vyu} is the inclusion of PDF ratios in the shower evolution.
As regular PDF grids cannot be used to evaluate PDFs at factorisation scales down to the asymptotic shower-cutoff scales, the approach derived in \cite{vanBeekveld:2022ukn} is adopted.
Specifically, a set of toy PDFs is constructed at some starting scale $\mu_{\mathrm{F},0} \sim \mathcal{O}(1~\GeV)$ and evolved to an upper scale $\mu_{\mathrm{F},\mathrm{max}}$.
To avoid evolving the PDF to arbitrarily small scales, the PDF scales $\muF$ are subsequently mapped to shower scales $\mu_\mathrm{PS}$ by matching the two evolutions via
\begin{equation}
  \int\limits^{\mu_{\mathrm{F},\mathrm{max}}^2}_{\muF^2} \frac{\D q^2}{q^2}\,\frac{\alpha_{\mathrm{s},\mathrm{PDF}}(q^2)}{2\uppi} = \int\limits^{\mu_{\mathrm{PS},\mathrm{max},}^2}_{\mu_\mathrm{PS}^2} \frac{\D q^2}{q^2}\,\frac{\alpha_{\mathrm{s},\mathrm{PS}}(q^2)}{2\pi}
\end{equation}
and solving for $\muF$ in dependence of $\mu_\mathrm{PS}$.
The PDF evolution of the toy PDF grid is performed using \hoppet v2.2.1 \cite{Salam:2008qg,Karlberg:2025hxk}, utilising its python interface.
As the tests here are performed in the strict leading-colour limit, the PDF evolution implemented in \hoppet has to be altered to reflect this.
The public python bindings of \hoppet do not give access to the colour factors, so that this change has to be done by manipulating its \texttt{qcd} module directly.
In the following, a five-flavour toy PDF set is used with starting conditions as defined in appendix A.3 of \cite{vanBeekveld:2022ukn}.
In particular, the starting scale is set to $\mu_{\mathrm{F},0} = 1~\GeV$ with $\alpha_{\mathrm{s},\mathrm{PDF}}(\mu_{\mathrm{F},0}^2) = 0.5$ and the PDF is evolved to $\mu_{\mathrm{F},\mathrm{max}}=10^7~\GeV$.

\begin{figure}[t]
  \centering
  \includegraphics[width=0.49\textwidth]{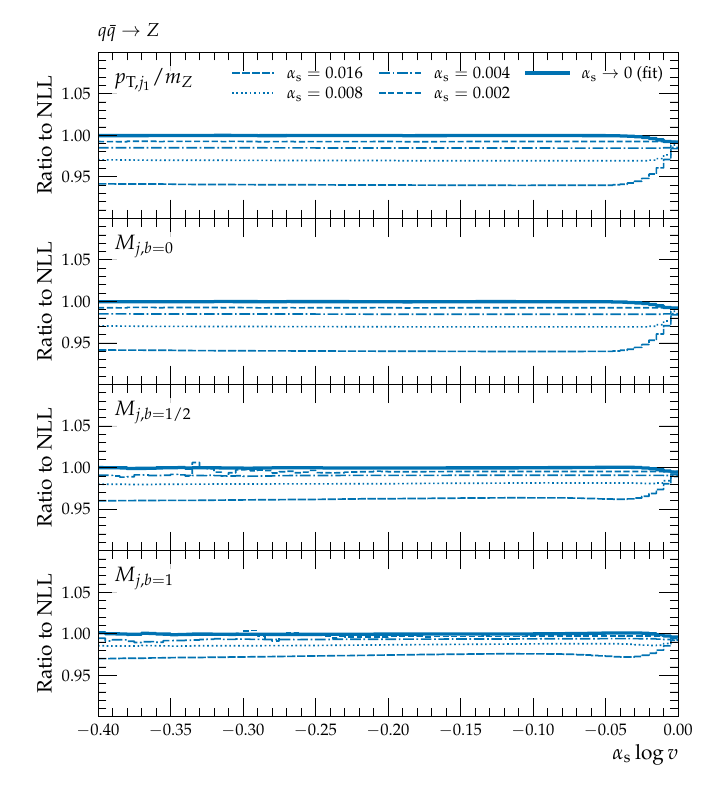}
  \includegraphics[width=0.49\textwidth]{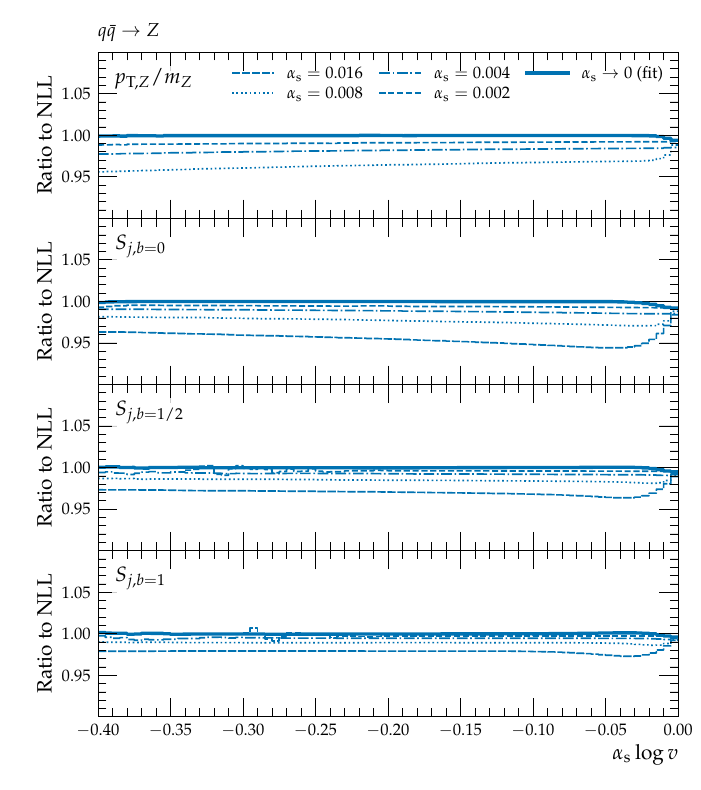}
  \caption{Numerical tests of the logarithmic accuracy of the \apollo shower for global observables in $q\bar{q} \to Z$ at $\sqrt{s} = 5m_Z$ and $y_Z = 0$.}
  \label{fig:nllTestsqqZ}
\end{figure}

A suitable set of observables which, by now, have routinely been employed in the study of the logarithmic accuracy of parton-shower algorithms are those which relate to ``Lund tree shapes'' \cite{vanBeekveld:2025zjh}.
For these, simple analytic results can be obtained at NLL and in principle higher logarithmic accuracy.
This restricts the parameters in eq.~\eqref{eq:obsCAESAR} to $a=1$ and $b\equiv b_\ell$.
In particular, the following two sets of observables will be studied below, following \cite{vanBeekveld:2022ukn},
\begin{align}
  M_{j,b} &= \max\limits_{i \in \mathcal{J}_\mathrm{C/A}}\left\{\frac{p_{\mathrm{T},i}}{Q}\expo{-b\vert y-y_X\vert}\right\} \,, \label{eq:maxObs} \\
  S_{j,b} &= \sum\limits_{i \in \mathcal{J}_\mathrm{C/A}}\frac{p_{\mathrm{T},i}}{Q}\expo{-b\vert y-y_X\vert} \,, \label{eq:sumObs}
\end{align}
where the maximum and sum is taken over the set of Cambridge/Aachen jets $\mathcal{J}_\mathrm{C/A}$ \cite{Dokshitzer:1997in,Wobisch:1998wt}.
For $b=0$, the $S_{j,b}$ observable is identical to the $0$-jettiness \cite{Stewart:2010tn}.
At NLL, the multiple-emission function of the $M_{j,b}$ observables is unity, $\mathcal{F}_\mathrm{max} = 1$, while the $S_{j,b}$ observables require the usual multiple-emission function for additive observables \cite{vanBeekveld:2022ukn,vanBeekveld:2025zjh},
\begin{equation}
  \mathcal{F}_\mathrm{add} = \frac{\expo{-\gamma_\mathrm{E}R'}}{\Gamma(1+R')}\,.
\end{equation}

In addition, the transverse momentum of the first jet, $p_{\mathrm{T},j_1}/m_X$, and the transverse momentum of the final-state boson, $p_{\mathrm{T},X}/m_X$, will be considered below.
At NLL, the former agrees with the $M_{j,b=0}$ observable and therefore has a trivial multiple-emission function.
For the boson transverse-momentum distribution, the analysis below will focus only on the ``Sudakov peak'' region, in which the cumulative distribution can be expressed as in eq.~\eqref{eq:cumulantNLL} with multiple-emission function \cite{Frixione:1998dw,Monni:2016ktx,vanBeekveld:2022ukn},
\begin{equation}
  \mathcal{F}_{p_{\mathrm{T},X}} = \frac{\expo{-\gamma_\mathrm{E}R'}\Gamma\left(1-\frac{R'}{2}\right)}{\Gamma\left(1+\frac{R'}{2}\right)}\,.
  \label{eq:FNLLpTX}
\end{equation}
The region of asymptotically small values of $p_{\mathrm{T},X}$ requires impact-parameter-space resummation and is not considered here, but may may be reconsidered in subsequent work.
Special attention has to be paid for the $p_{\mathrm{T},X}$ observables, as the multiple-emission function in eq.~\eqref{eq:FNLLpTX} contains a singularity at $R' = 2$, so that any sensible test must be performed in a region suitably far from this singularity.

\begin{figure}[t]
  \centering
  \includegraphics[width=0.49\textwidth]{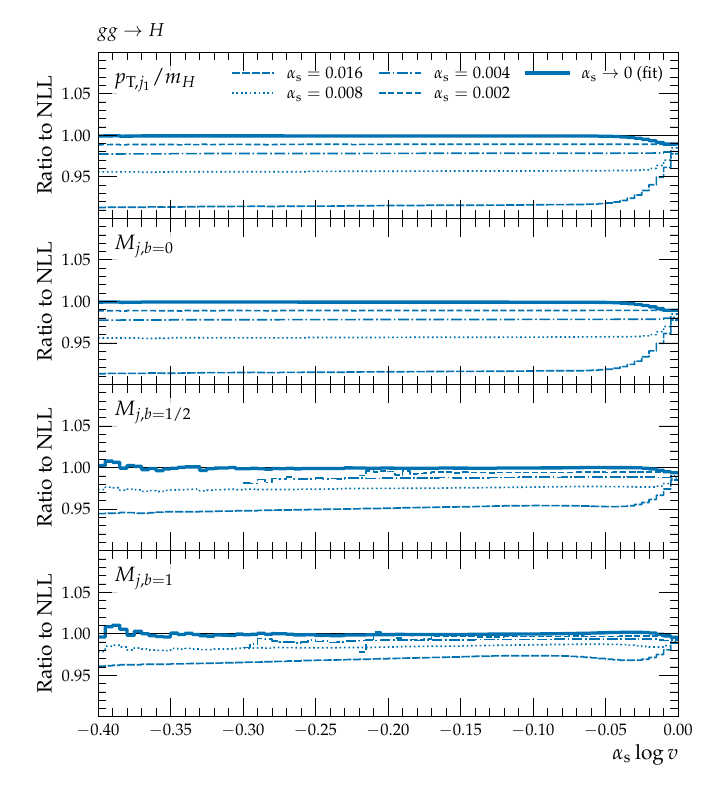}
  \includegraphics[width=0.49\textwidth]{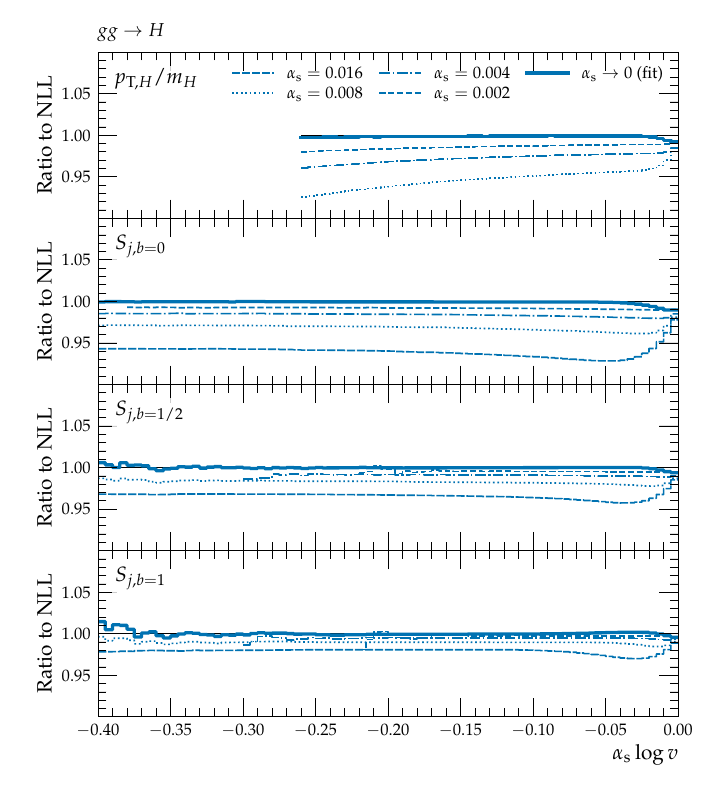}
  \caption{Numerical tests of the logarithmic accuracy of the \apollo shower for global observables in $gg \to H$ at $\sqrt{s} = 5m_H$ and $y_H = 0$.}
  \label{fig:nllTestsggH}
\end{figure}

Below, the tests will be carried out for the $d\bar{d} \to Z$ and $gg\to H$ processes with $\sqrt{s} = 5m_X$ and fixed $y_X=0$.
The masses of the $Z$- and the Higgs boson are taken to be $m_Z = 91.1876~\GeV$ and $m_H = 125.0~\GeV$, respectively.
Jets are defined using the Cambridge/Aachen jet algorithm with radius $R=1.0$ \cite{Dokshitzer:1997in,Wobisch:1998wt}.
The numerical limit $\alphas\to 0$ is taken by running the shower with four values of the strong coupling,
\begin{equation*}
  \alphas \in \left\{0.016,\, 0.008,\, 0.004,\, 0.002\right\}\,,
\end{equation*}
and a subsequent bin-wise linear interpolation in $\alphas L$.
The ratio of the shower prediction to the NLL reference result for the four values of the strong coupling and the $\alphas \to 0$ fit are shown in figs.~\ref{fig:nllTestsqqZ} and \ref{fig:nllTestsggH} for the $d\bar{d}\to Z$ and $gg\to H$ processes, respectively.
Each figure shows eight panels, containing the individual ratios for the $p_{\mathrm{T},j_1}$ and $p_{\mathrm{T},X}$ observables as well as for $M_{j,b}$ and $S_{j,b}$ for $b \in \left\{0, \frac{1}{2}, 1\right\}$.

The ratios shown in fig.~\ref{fig:nllTestsqqZ} appear mostly flat below $\alphas L \lesssim -0.05$ for all non-vanishing values of the strong coupling, with only a very little slope difference seen in the $p_{\mathrm{T},Z}$ and $S_{j,0}$ distributions for larger coupling values.
For the $gg\to H$ process shown in fig.~\ref{fig:nllTestsggH}, differences between coupling values are more pronounced, with a clearly visible shape difference of the ratio for the $p_{\mathrm{T},H}$ distribution towards $\alphas L \approx -0.25$.
This is due to the fact that the singularity of $\mathcal{F}_{p_{\mathrm{T},X}}$ at $R'=2$ translates into a singularity at $\alphas L \approx -0.32$ for the Higgs-production process, while it corresponds to a singularity at $\alphas L \approx -0.48$ for the $Z$-production process.
In either process, a clear linear scaling with $\alphas L$ is visible in the ratios, with an extrapolation $\alphas \to 0$ consistent with the NLL reference.
It can therefore be concluded that the construction of the \apollo shower is compatible with the construction of the NLL resummation and that, at least for the observables considered here, \apollo is formally consistent with the NLL result.

Similar tests as conducted here may in principle be envisioned for non-global observables or non-exponentiating observables, as done e.g.\ in \cite{vanBeekveld:2022ukn}.
It is expected that the python framework developed here for logarithmic accuracy tests straightforwardly extends to these cases, so that this may be revisited in future work.

\subsection{Comparison to \pythia}
\label{subsec:comparisonPythia}

\begin{figure}[t]
  \centering
  \includegraphics[width=0.49\textwidth]{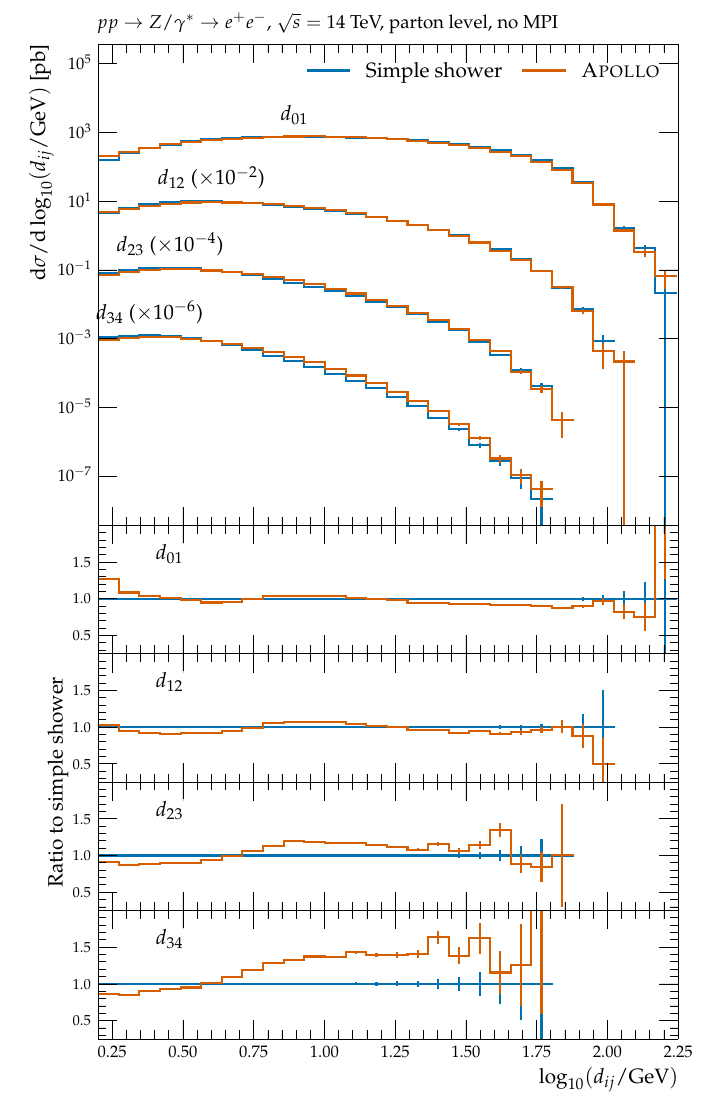}
  \includegraphics[width=0.49\textwidth]{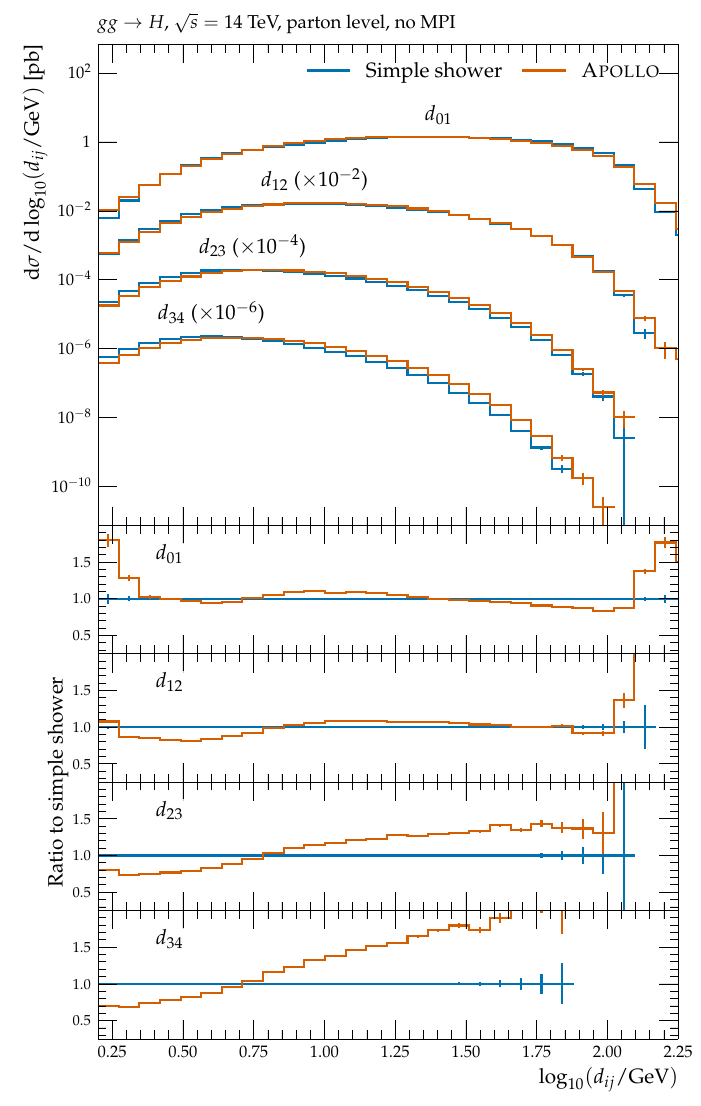}
  \caption{Comparison of \apollo predictions for $k_\mathrm{T}$ splitting scales in the Drell-Yan (left) and gluon-fusion Higgs production (right) processes.
    Predictions are shown at parton level and without MPI.}
  \label{fig:kTscales}
\end{figure}

Here, the \apollo shower is compared against \pythia's default $p_\mathrm{T}$-ordered shower algorithm, nowadays referred to as the ``simple shower''.
The comparisons are conducted for $pp$ collisions at $\sqrt{s} = 14~\TeV$, with only final-state and initial-state QCD showers enabled in both cases.
That is, multi-parton interactions, the modelling of primordial transverse momentum, and hadronisation are switched off.
In both showers, second-order running of $\alphas$ with $\alphas(m_Z) = 0.118$ is used in conjunction with the CMW scheme.
It should be reiterated that the CMW scheme is applied differently in the simple shower and \apollo, as it is incorporated into the strong coupling in the former, whereas it is applied as an explicit factor on the scalar part of the branching kernel in the latter.
This may induce small differences in hard-collinear regions of the phase space.
The shower starting scale is set to the factorisation factorisation scale in both shower algorithms and the shower cutoff is taken to be $p_{\mathrm{T},\mathrm{min}} = 1~\GeV$, although this translates into different effective scales, due to slightly different definitions of the evolution variable.
In \pythia, the smooth cutoff in the initial-state shower is disabled by forcing $p_{\mathrm{T},0}^\mathrm{ref} = 0~\GeV$, so that the cutoff is sharp at $p_{\mathrm{T},\mathrm{min}}$.

Below, the comparison is done for showers in the Drell-Yan and gluon-fusion Higgs-production processes, both modelled at leading order using \pythia's internal processes.
The analysis is performed with \rivet, using the \texttt{MC\_ZKTSPLITTINGS} analysis with $66~\GeV \leq m_{\ell\bar{\ell}} \leq 116~\GeV$ in case of the Drell-Yan process, and \texttt{MC\_HKTSPLITTINGS} with an on-shell Higgs and $115~\GeV \leq m_H \leq 135~\GeV$ for the Higgs-production process.

Fig.~\ref{fig:kTscales} shows the comparison of the one-jet, two-jet, three-jet, and four-jet splitting scales in the $k_\mathrm{T}$ algorithm.
In both processes, reasonable agreement of the order of 10\% is found between \pythia and \apollo for the one-jet and two-jet splitting scales.
The three-jet splitting scale $d_{23}$ shows larger differences, of up to 20-40\% in the region $d_{34} \gtrsim 5~\GeV$.
This difference grows for the four-jet splitting scale $d_{34}$, where the ratio is of the order of $1.5$ in both processes.
In all cases, larger differences between \apollo and \pythia are observed in the gluon-fusion Higgs-production process, $gg\to H$.

The observed differences are largely in line with expectations, because both showers include a matrix-element correction for the first branching, thus yielding similar one-jet rates.
Starting from the second branching, differences in the shower evolution, recoil handling and coupling scales lead to growing differences between the two showers, as neither includes a fixed-order correction at these multiplicites.
This effect could be mitigated by including, for instance, CKKW-L merging in both cases, which would lead to a better agreement in the hard phase-space region towards the right-hand side of the figures.
The implementation of the merging algorithm in \apollo will be validated in the next section.

\subsection{Validation of the merging scheme}
\label{subsec:mergingTests}

The implementation of the CKKW-L merging algorithm in \apollo rests on the existing merging framework in \pythia, which underwent significant testing over the last decade.
In order to validate the extension to the \apollo shower, it is therefore sufficient to test the correct construction of shower histories and calculation of shower evolution scales, which are the primary inputs to the CKKW-L algorithm and required extension in the existing machinery.

A well-established test of merging schemes is to study the smoothness and composition of $k_\mathrm{T}$ splitting scales up to the merged multiplicity.
Any mismatch between the shower evolution and the clustering sequences as well as any incorrect assignment of shower histories or evolution variables will appear as discontinuities in the splitting-scale spectra.

In the following, this test is carried out in the Drell-Yan process with up to six jets\footnote{In principle, it is possible to carry out these tests also at higher multiplicities. However, the number of shower histories grows factorially and becomes intractable for more than six additional jets in a non-sectorised shower, cf.~e.g.~\cite{Hoche:2019flt,Brooks:2020mab}, easily taking up memory of several tens of gigabytes. Since the goal here is to test the default construction of histories, without resorting to a deterministic procedure, the tests are carried out only with up to six additional jets.}, using the event files of \cite{Hoche:2019flt} in the HDF5 event-file format \cite{Hoche:2019flt,Bothmann:2023ozs}, previously also used to validate the efficiency gains in sectorised merging approaches \cite{Brooks:2020mab}.
This enables algorithmic checks of the history construction for non-trivial high-multiplicity configurations.
In order to focus on shower effects only, the merging is performed with initial- and final-state radiation only, i.e., without multi-parton interaction, primordial transverse-momentum modelling, and hadronisation.
The merging is performed using a merging scale in the $k_\mathrm{T}$ algorithm \cite{Catani:1993hr,Ellis:1993tq}, with radius $0.4$ and a merging scale $t_{\mathrm{MS}} = k_{\mathrm{T},\mathrm{MS}}^2 = (20~\GeV)^2$.
This is matched by performing the analysis with the $k_\mathrm{T}$ algorithm with the same jet radius, using an extension of the \texttt{MC\_ZKTSPLITTINGS} \rivet routine to include all splitting scales up to $d_{56}$.

\begin{figure}[t]
  \centering
  \includegraphics[width=0.49\textwidth]{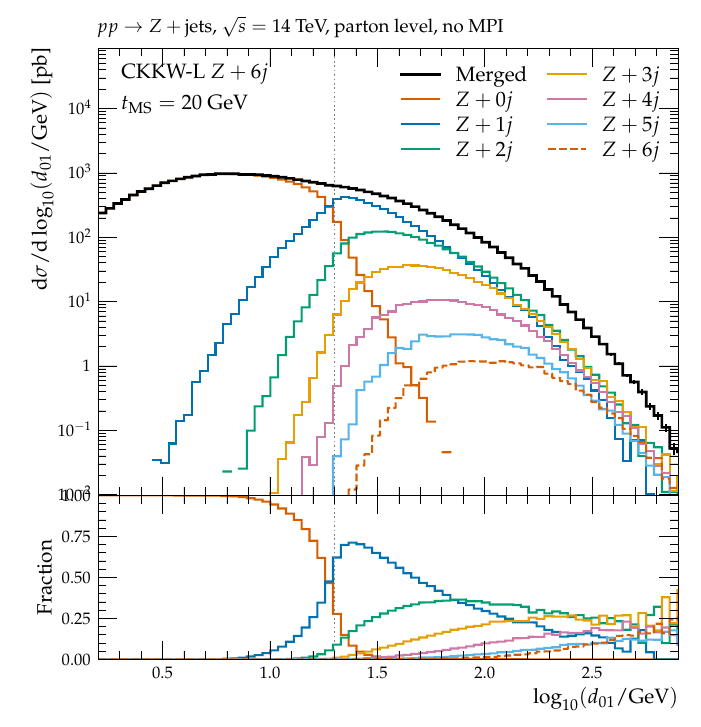}
  \includegraphics[width=0.49\textwidth]{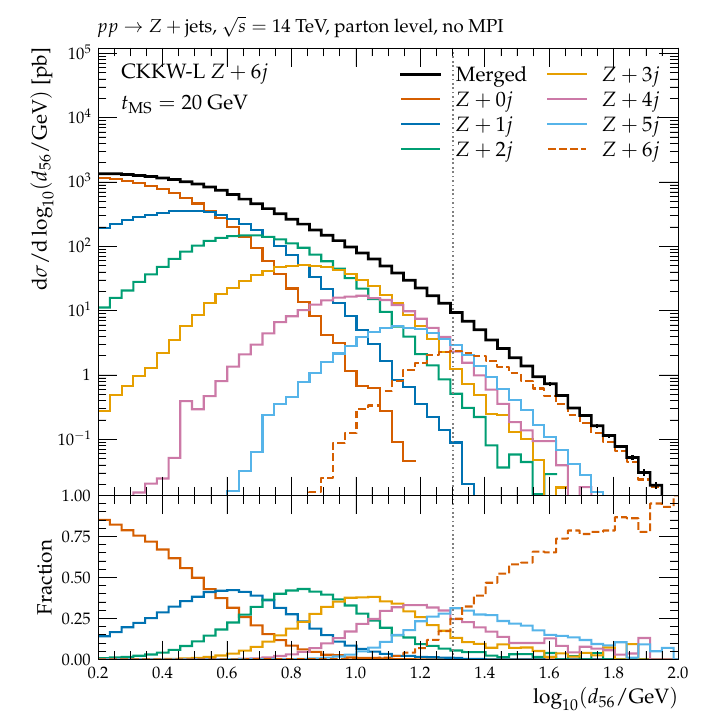}
  \caption{Merged predictions at parton level and without MPI of the one-jet (left) and six-jet (right) $k_\mathrm{T}$ splitting scales in the Drell-Yan process at $\sqrt{s}=14~\TeV$.
    The merging is performed using the CKKW-L algorithm using the $Z+\mathrm{jets}$ event files with up to six jets from \cite{Hoche:2019flt}.
    The relative contribution of the different multiplicities after merging is shown by the coloured lines.}
  \label{fig:mergingValidation}
\end{figure}

Fig.~\ref{fig:mergingValidation} show merged predictions for the one-jet and six-jet splitting scales $d_{01}$ and $d_{56}$ as well as individual multi-jet contributions to the full result.
It is visible that the merged predictions shows no discontinuities and individual contributions take over smoothly from each other, as can be inferred from the ratio panels below the main plots, which show the relative contribution of each sample.
Additional plots for the other splitting scales are collected in appendix \ref{sec:furtherMergingPlots}.

\section{Phenomenological applications}
\label{sec:applications}

In this section, predictions obtained with the \apollo shower are compared to experimental data in the Drell-Yan process, section \ref{subsec:applicationsDY}, and in QCD dijet production, section \ref{subsec:applicationsQCD}.
In all cases, predictions are shown at the hadron level and including MPI.
The strong coupling is evaluated at second order with a value of $\alphas(m_Z)=0.118$ in the $\overline{\mathrm{MS}}$ scheme and CMW corrections on the scalar contributions.
Renormalisation-scale uncertainties are calculated using the automated variation framework in \pythia \cite{Mrenna:2016sih}, including the soft correction to the variation, routinely employed in \pythia.
The shower is started at the factorisation scale and the shower cutoff is set to $t_\mathrm{c} = 1~\GeV^2$.
A preliminary tune of the main kinematic parameters in the Lund string model is used, yielding
\begin{verbatim}
  StringPT:sigma = 0.3371
  StringZ:aLund  = 0.5925
  StringZ:bLund  = 0.6070
\end{verbatim}
In addition, the value of the primordial transverse momentum is set to
\begin{verbatim}
  BeamRemnants:primordialKThard = 1.8
  BeamRemnants:primordialKTsoft = 0.25
\end{verbatim}
which yields reasonable agreement of the low end of the transverse-momentum distribution of the $Z$ boson with experimental data.
All other parameters are taken from the \vincia tune \cite{Brooks:2020upa}, which in turn is based on \pythia's Monash tune \cite{Skands:2014pea}.
Predictions are obtained in the five-flavour scheme, where all quarks, except the top quark, are treated as massless.

\subsection{Drell-Yan}
\label{subsec:applicationsDY}

As a first application of the ISR evolution, predictions obtained with \apollo for the distribution of the transverse momentum of the $Z$ boson and the angular variable $\phi^*_\eta$ in the Drell-Yan process at the LHC with $\sqrt{s}=13~\TeV$ are compared to data from the ATLAS experiment \cite{ATLAS:2019zci}.
The angle $\phi^*_\eta$ relates to the opening angle of the Drell-Yan lepton pair and has been defined in \cite{Banfi:2010cf}.
It is directly sensitive to the transverse momentum of the $Z$ boson.
As it is well known that showers starting from the factorisation scale $\muF\sim m_Z$ are incapable of describing these observables above $p_{\mathrm{T},Z} \sim 20~\GeV$, predictions are obtained with CKKW-L merging of the internal $pp\to Z$ and $pp\to Z+j$ processes in \pythia: \texttt{WeakSingleBoson:ffbar2gmZ}, \texttt{WeakBosonAndParton:qqbar2gmZg}, and \texttt{WeakBosonAndParton:qg2gmZq}.
The merging scale is defined through the $k_{\mathrm{T}}$ algorithm with $D=0.4$ and set to $\sqrt{t_\mathrm{MS}} = 20~\GeV$, with variations to $\sqrt{t_\mathrm{MS}} = 10~\GeV$ and $\sqrt{t_\mathrm{MS}} = 30~\GeV$.
The renormalisation and factorisation scales are set to the invariant mass of the system, $\muR^2 = \muF^2 = \hat{s}$.

\begin{figure}[t]
  \centering
  \includegraphics[width=0.49\textwidth]{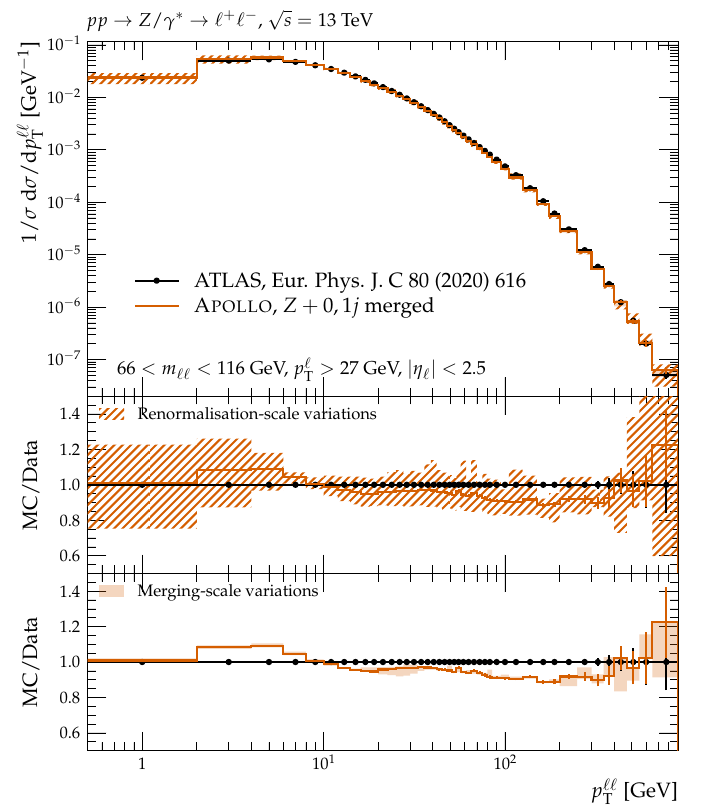}
  \includegraphics[width=0.49\textwidth]{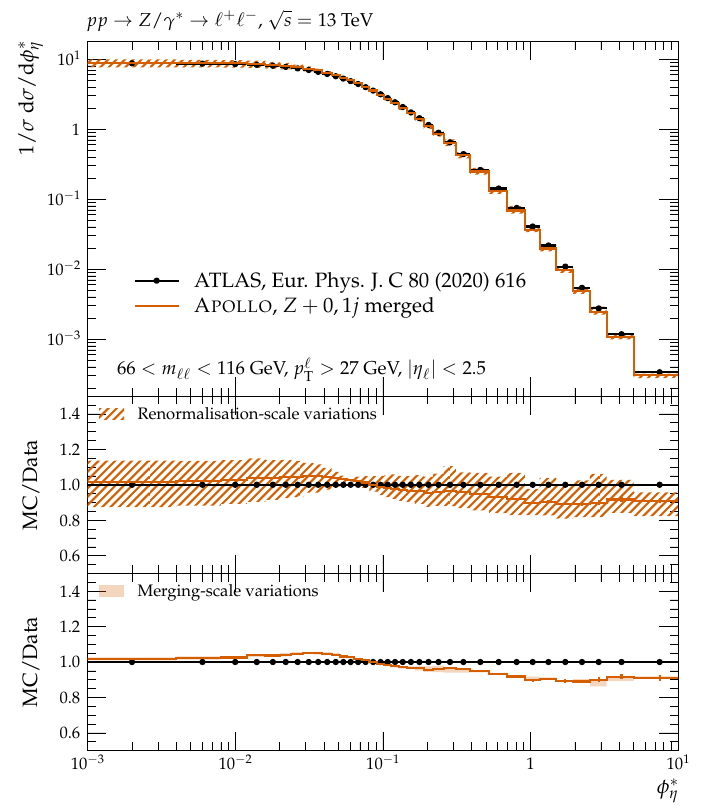}
  \caption{\apollo predictions for the transverse momentum of the $Z$ boson (left) and the angular variable $\phi^*_\eta$ (right) in the Drell-Yan process at the LHC with $\sqrt{s}=13~\TeV$ in comparison to data from the ATLAS experiment \cite{ATLAS:2019zci}.
  Predictions are at the hadron level, including MPI, and are obtained through CKKW-L merging of the $pp\to Z$ and $pp\to Z+j$ process internally in \pythia.}
  \label{fig:phenoZpT}
\end{figure}

Figure \ref{fig:phenoZpT} shows the comparison of the \apollo predictions for $p_{\mathrm{T}}^{\ell\ell}$ and $\phi^*_\eta$ to the ATLAS data.
In the region of intermediate transverse momentum, $10~\GeV \lesssim p_{\mathrm{T}}^{\ell\ell} \lesssim 70~\GeV$, good agreement between \apollo and the data is found, whereas the theoretical prediction undershoots the data by about 10\% in the region $p_{\mathrm{T}}^{\ell\ell}\gtrsim 70~\GeV$.
The latter is expected, as this region receives contributions from higher-multiplicity final states, which are not included in the $Z+0,1j$ merged prediction considered here.
A more faithful description of this region would be obtained by including higher-multiplicity configurations into the merging.
\pythia internally only contains the $pp\to Z$ and $pp\to Z+j$ process, so that higher multiplicities have to be obtained through external process-level event generators, which is not considered here.
The first bin, $p_{\mathrm{T}}^{\ell\ell} \leq 2~\GeV$, is subject to non-perturbative corrections from MPI modelling and changes considerably depending on the value of the primordial $k_{\mathrm{T}}$.

A similar level of agreement is found between the \apollo prediction and the ATLAS data in case of the $\phi_\eta^*$ distribution, where the two curves in fig.~\ref{fig:phenoZpT} are in close agreement over the entire spectrum $10^{-3} \lesssim \phi_\eta^* \lesssim 1$, with a considerably smaller ``wiggle'' of the order of 5\% in the region $0.02 \lesssim \phi_\eta^* \lesssim 0.2$.
As for the transverse-momentum distribution, the theoretical prediction undershoots the data in the tail, $\phi_\eta^* \gtrsim 1$, which can again be attributed to the missing higher-multiplicity fixed-order input in the merged prediction.
The first bin of the distribution is again susceptible to sizable changes depending on the modelling of MPI and the value of the primordial $k_{\mathrm{T}}$.

For both observables, the impact of the merging-scale variation is largely negligible, with only very mild effects in the region $20~\GeV \lesssim p_{\mathrm{T}}^{\ell\ell} \lesssim 40~\GeV$.
Renormalisation-scale uncertainties, on the other hand, are of the order of ten percent, in line with the expectation at this level of accuracy.

\subsection{QCD dijet production}
\label{subsec:applicationsQCD}

In this subsection, predictions obtained with \apollo are compared to data in QCD dijet production from the ATLAS and CMS experiments.
The hard process is generated with \pythia, using the \texttt{HardQCD:all} process class.
with the renormalisation and factorisation scales set to the geometric mean of the squared transverse masses of the two outgoing partons,
\begin{equation}
  \muR^2 = \muF^2 = \sqrt{\left(p_{\mathrm{T}}^2+m_3^2\right)\left(p_{\mathrm{T}}^2+m_4^2\right)}\,.
\end{equation}

\begin{figure}[t]
  \centering
  \includegraphics[width=0.49\textwidth]{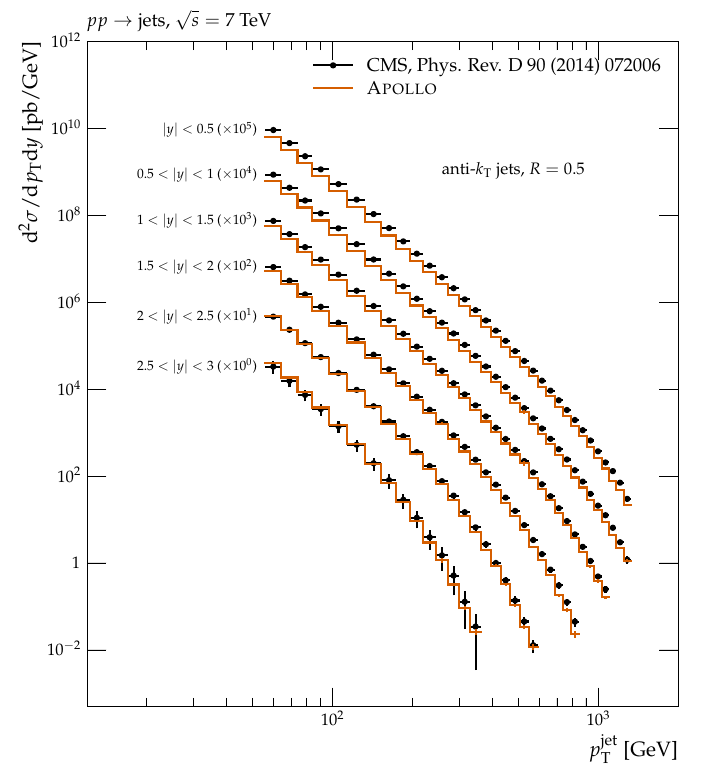}
  \includegraphics[width=0.49\textwidth]{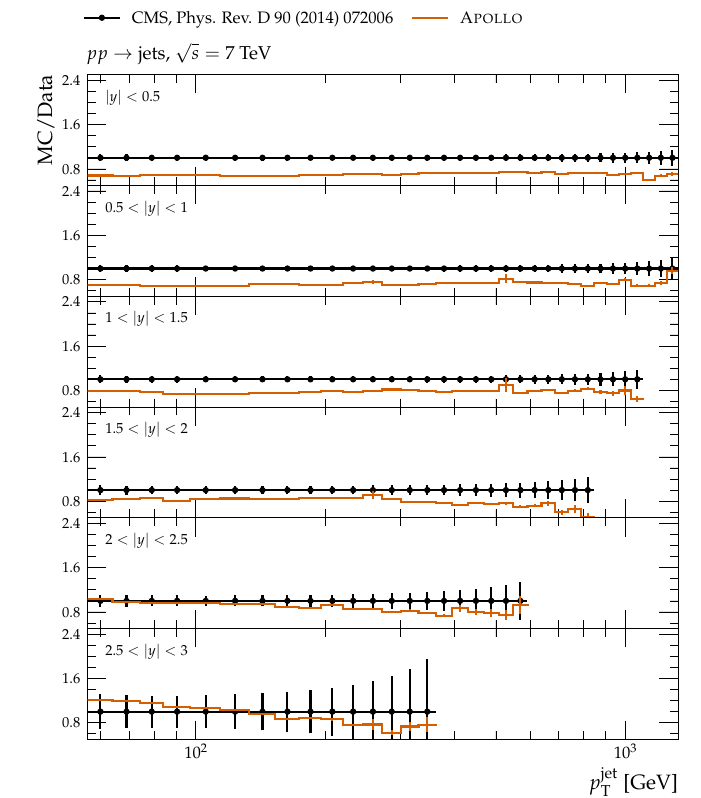}
  \includegraphics[width=0.49\textwidth]{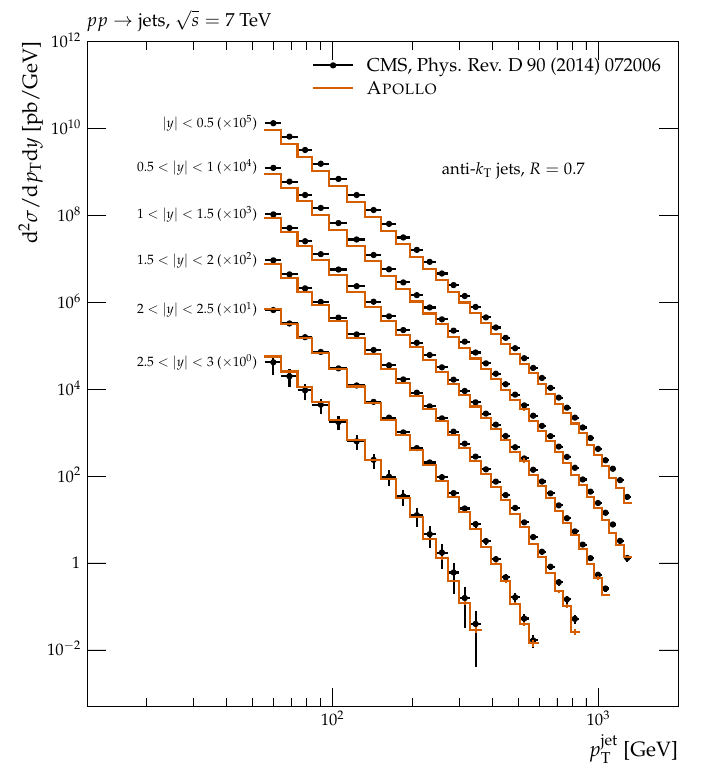}
  \includegraphics[width=0.49\textwidth]{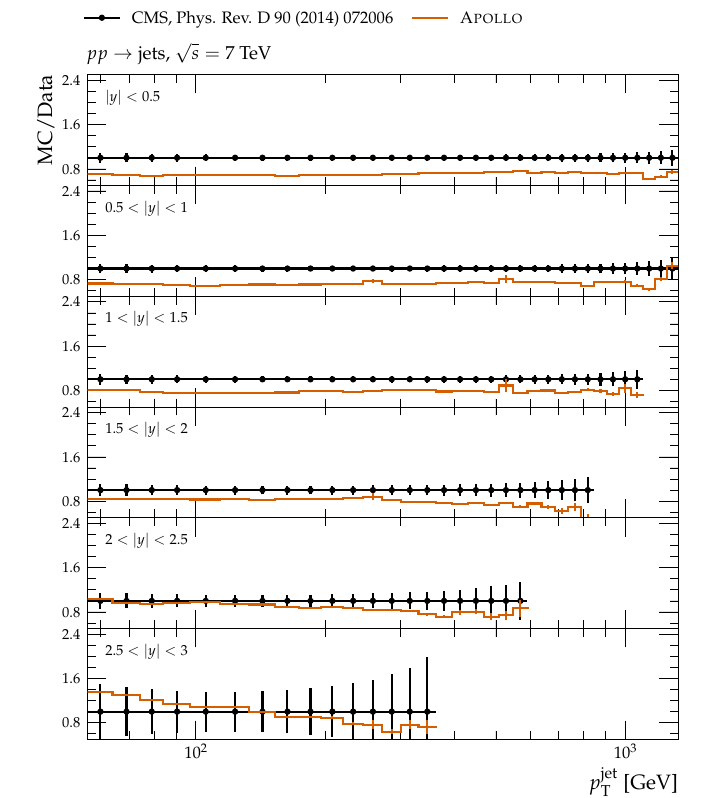}
  \caption{\apollo predictions for inclusive jet cross sections using the anti-$k_\mathrm{T}$ algorithm with $R=0.5$ (\textit{top}) and $R=0.7$ (\textit{bottom}) in QCD dijet production at the LHC with $\sqrt{s}=7~\TeV$ in comparison to data from the CMS experiment \cite{CMS:2014nvq}.
  Predictions are at the hadron level, including MPI, and are obtained at LO with the internal $pp\to jj$ processes in \pythia.}
  \label{fig:phenoQCDpTj}
\end{figure}

Figure \ref{fig:phenoQCDpTj} compares predictions obtained with \apollo for the inclusive jet transverse-momentum distributions the data from the CMS experiment \cite{CMS:2014nvq}, obtained with the anti-$k_\mathrm{T}$ algorithm \cite{Cacciari:2008gp} with a jet radius of $R=0.5$ and $R=0.7$.
The shower predictions are in fairly good agreement with the data, given the LO+PS accuracy obtained here.
For both jet radii, the conclusions are similar, with a visible shape difference of the theory prediction with respect to the experimental data at large $\vert y\vert \geq 2$, which, however, is mostly within the large experimental uncertainties in these rapidity bins.
At central rapidities, $\vert y\vert < 2$, the shape difference vanishes, but a small normalisation difference appears, visible in the ratio panels on the right-hand side of the figures.
The normalisation difference is most pronounced in the two rapidity bins $\vert y\vert < 0.5$ and $0.5 < \vert y\vert < 1$, where the \apollo prediction is about 15-20\% low compared to the data.
In the central region, the normalisation difference between the theoretical predictions and the data is in line with the NLO $K$-factor \cite{Chen:2022tpk}.

\begin{figure}[t]
  \centering
  \includegraphics[width=0.49\textwidth]{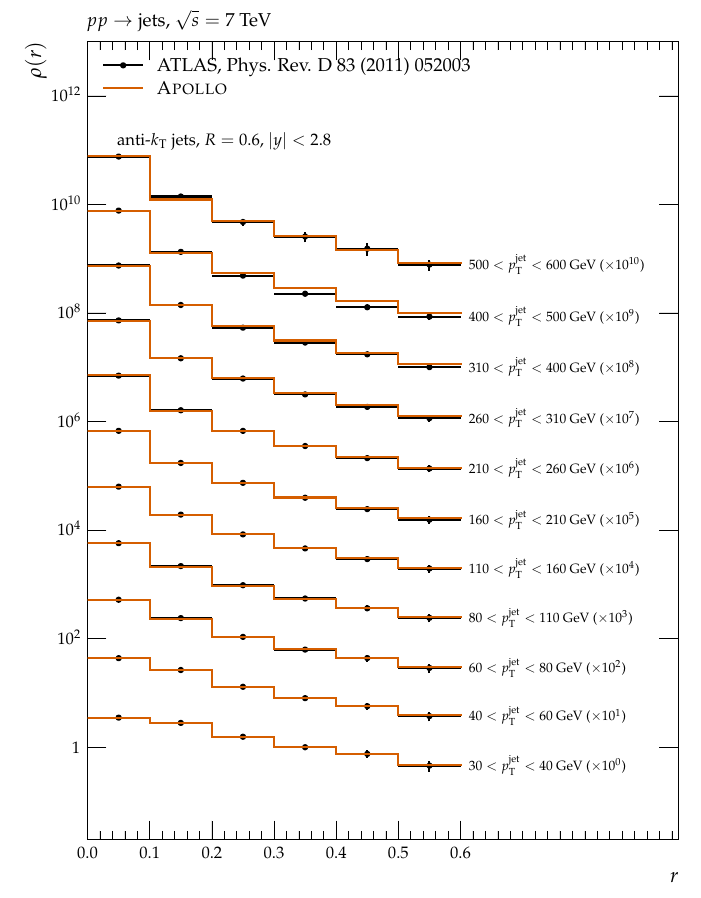}
  \includegraphics[width=0.49\textwidth]{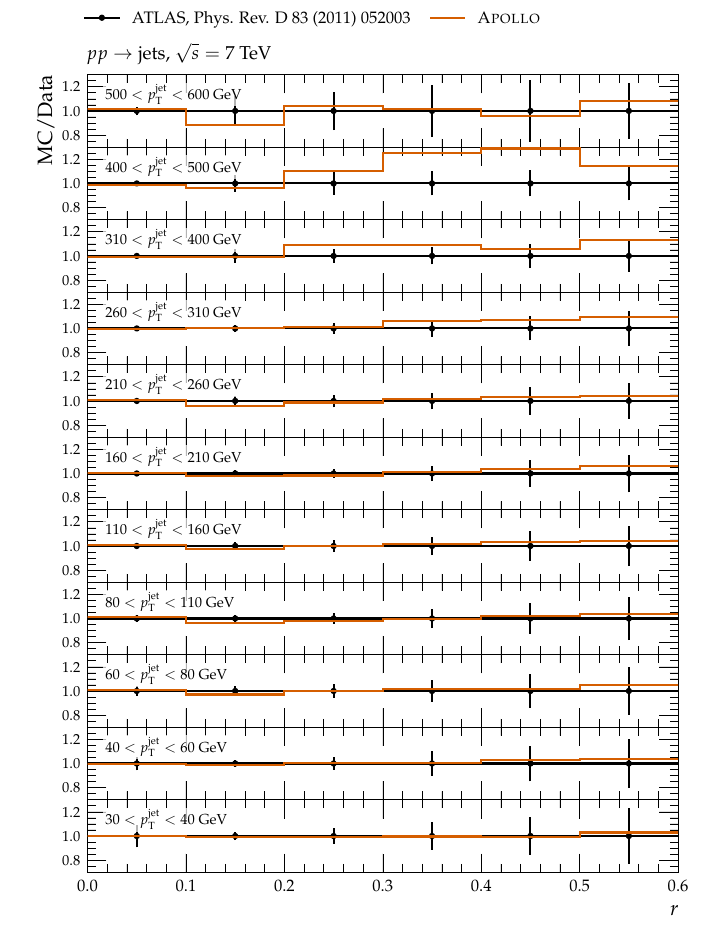}
  \caption{\apollo predictions for the differential jet shape $\rho(r)$ in QCD dijet production at the LHC with $\sqrt{s}=7~\TeV$ in comparison to data from the ATLAS experiment \cite{ATLAS:2011bvd}.
  Predictions are at the hadron level, including MPI, and are obtained at LO with the internal $pp\to jj$ process in \pythia.}
  \label{fig:phenoQCDr}
\end{figure}

In figure \ref{fig:phenoQCDr}, \apollo predictions for the differential jet shape $\rho(r)$ is compared to experimental data from the ATLAS experiment \cite{ATLAS:2011bvd}.
The \apollo predictions agree to within 5\% with the experimental data in the bins $p_\mathrm{T}^\mathrm{jet} < 260~\GeV$ in this case.
For the four bins with $p_\mathrm{T}^\mathrm{jet}>260~\GeV$, slightly larger differences of around 10\% are observed, with some larger ratios of around 20\% in the bin $400~\GeV < p_\mathrm{T}^\mathrm{jet} < 500~\GeV$ for $0.2 \leq r \leq 0.5$.

\section{Conclusions}
\label{sec:conclusions}

Novel parton-shower algorithms which are consistent with a formal logarithmic accuracy beyond LL are starting to become widely available as standalone programs \cite{Dasgupta:2020fwr,Hamilton:2020rcu,Hamilton:2021dyz,Karlberg:2021kwr,vanBeekveld:2026wnj,vanBeekveld:2022zhl,vanBeekveld:2022ukn,vanBeekveld:2023chs,Hamilton:2023dwb,vanBeekveld:2025lpz,vanBeekveld:2024wws,vanBeekveld:2024qxs,Nagy:2020rmk,Helliwell:2025krf} and in the multi-purpose event generators such as \sherpa \cite{Herren:2022jej,Hoche:2025anb,Assi:2023rbu,Hoche:2024dee,Hoche:2025gsb} and \herwig \cite{Bewick:2019rbu,Forshaw:2020wrq,Holguin:2026trd}.
Here, the extension of the \apollo parton-shower framework \cite{Preuss:2024vyu} in \pythia to initial-state radiation was presented.
The shower algorithm is based on the idea of decomposing branching kernels into terms arising in scalar QCD and purely spin-dependent remainders \cite{Campbell:2025lrs}.
This treatment allows for a separate treatment of these contributions in the shower, in turn allowing for more fine-grained control over individual strong-coupling schemes, kinematic maps, and fixed-order corrections in the two.

The underlying ideas of the global transverse recoil scheme have been validated through fixed-order tests of the shower kinematics in the soft limit as well as dedicated tests of the logarithmic accuracy in the limit of vanishing strong coupling, $\alphas\to 0$.
These tests follow a history of tests pioneered by the \panscales collaboration and establish the correct resummation of terms up to NLL in \apollo for a wide range of continuously global observables in colour-singlet production processes.

The implementation of the shower algorithm in \pythia has been extensively tested by comparing to the default simple shower on the parton level.
The internal merging algorithm in \pythia has been extended to work with the evolution variable, branching kernels, and kinematics used by \apollo, opening the possibility to perform LO merging in the CKKW-L \cite{Lonnblad:2001iq,Lonnblad:2011xx} or UMEPS \cite{Lonnblad:2012ng} schemes, as well as NLO merging in the NL3 \cite{Lavesson:2008ah} and UNLOPS schemes \cite{Lonnblad:2012ix,Bellm:2017ktr}.
As dedicated NLO matching for \apollo is not yet available, the application has been limited to the LO CKKW-L scheme.
A careful validation of the CKKW-L scheme in \apollo has been performed by studying the contributions of higher-multiplicity configurations to $k_\mathrm{T}$ splitting scales in the $pp \to Z+\mathrm{jets}$ process with up to six additional jets, using HDF5 event samples from \cite{Hoche:2019flt}.

Finally, a first comparison to experimental data has been performed, by studying the Drell-Yan and QCD dijet production processes at the LHC.
In all observables considered here, reasonable agreement has been found between predictions obtained with \apollo and the experimental measurements, in line with the expected accuracy of the prediction, which so far has been limited to LO on the fixed-order side.

As the next steps, the inclusion of non-vanishing quark masses and the implementation of NLO matching will be prioritised.
It is further planned to release the \apollo parton-shower framework as part of the \pythia 8.3 series in the near future.

\acknowledgments
I would like to thank the \pythia collaboration for continuous support of the \apollo project and in particular Christian Bierlich, Yiannis Polychronakos, Peter Skands, and Manuel Szewc for many interesting discussions on primordial transverse momentum and initial-state parton evolution.
I also thank Christian Bierlich and Peter Skands for helpful comments on this manuscript.
This work has received support from the Deutsche Forschungsgemeinschaft (DFG) under grant 396021762 - TRR 257: Particle Physics Phenomenology after the Higgs Discovery.

\paragraph{LLM Disclaimer}
The implementation of the \apollo parton shower in \pythia has been carried out by the author.
Anthropic Claude Opus (versions 5, 5.2, and 5.5), Anthropic Claude Fable (versions 5.1 and 5.2), and OpenAI GPT (versions 6 Astra, 6.2 Astra, and 6.2 Sol) have been used for tests, debugging, and efficiency improvements of the shower implementation.
Each line of LLM-generated code has been carefully reviewed and independently validated by the author, strictly in accordance with \pythia's LLM policy.
The author takes full responsibility for the implementation.
This manuscript is entirely human written: No piece of text has been generated, improved, or reviewed by an LLM in the preparation of this work.

\appendix

\section{Inverse shower kinematics}
\label{sec:inverseKin}
The ISR branching map of eq.~\eqref{eq:apolloISRkin} is exactly inverted by
\begin{equation}
  \begin{split}
    \tilde{p}_{ij}^\mu &= z\,p_i^\mu\,, \\
    \tilde{K}^\mu &= K^\mu + p_j^\mu - (1-z)\,p_i^\mu\,.
  \end{split}
\end{equation}
with
\begin{equation}
  z = \frac{(p_i - p_j)n}{p_in}\,, \qquad n^\mu = K^\mu + p_j^\mu\,,
\end{equation}
and a subsequent boost $\tilde{K}^\mu \to K^\mu$.

The FSR global transverse recoil map of eq.~\eqref{eq:apolloFSRkinEmit} is exactly inverted by the following mapping,
\begin{equation}
  \begin{split}
    \tilde{p}_{ij}^\mu &= \frac{1}{z}p_i^\mu\,, \\
    \tilde{K}^\mu &= K^\mu + p_j^\mu - \frac{1-z}{z}\,p_i^\mu\,.
  \end{split}
\end{equation}
with
\begin{equation}
  z = \frac{p_in}{(p_i+p_j)n}\,, \qquad n^\mu = K^\mu + p_j^\mu\,,
\end{equation}
and a subsequent boost to realign the initial state with the beam axis.

The exact inverse of the local transverse recoil map given in eq.~\eqref{eq:apolloFSRkinSplit} reads
\begin{equation}
  \begin{split}
    \tilde p_{ij}^\mu &= \frac{\chi}{1 - y\chi^2(1+\kappa)}\left((1-y\chi)(p_i^\mu + p_j^\mu) - y\chi K^\mu\right)\,, \\
    \tilde K^\mu &= K^\mu + p_i^\mu + p_j^\mu - \tilde p_{ij}^\mu\,,
  \end{split}
\end{equation}
with
\begin{equation}
  y = \frac{s_{ij}}{2\tilde{p}_{ij}\tilde{K}}\,, \qquad \chi = \frac{2}{1+y+\sqrt{(1-y)^2-4y\kappa}}\,,
\end{equation}
where $2\tilde{p}_{ij}\tilde{K} = (p_i+p_j+K)^2-K^2$, $\tilde{K}^2 = K^2$, and $\kappa = K^2/(2\tilde{p}_{ij}\tilde{K})$.

\section{Additional splitting-scale plots}
\label{sec:furtherMergingPlots}

\begin{figure}[t]
  \centering
  \includegraphics[width=0.49\textwidth]{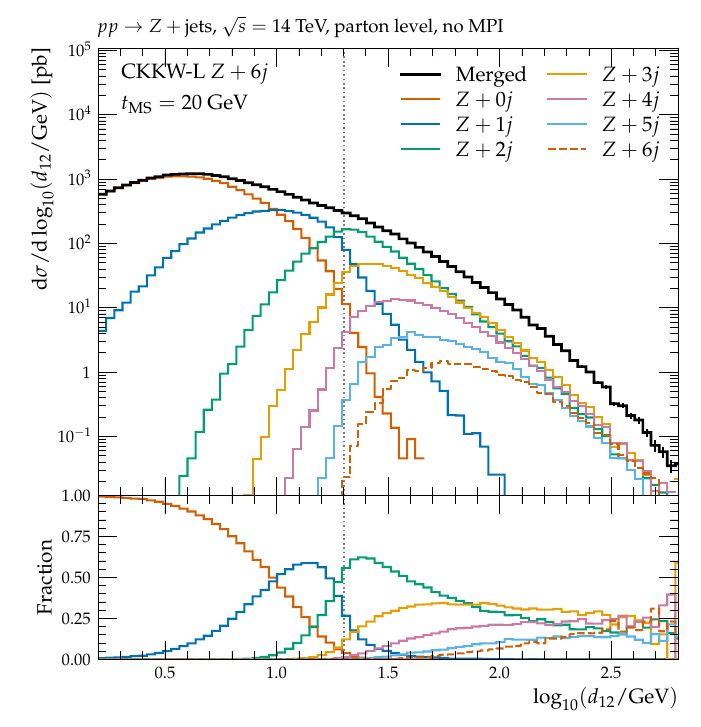}
  \includegraphics[width=0.49\textwidth]{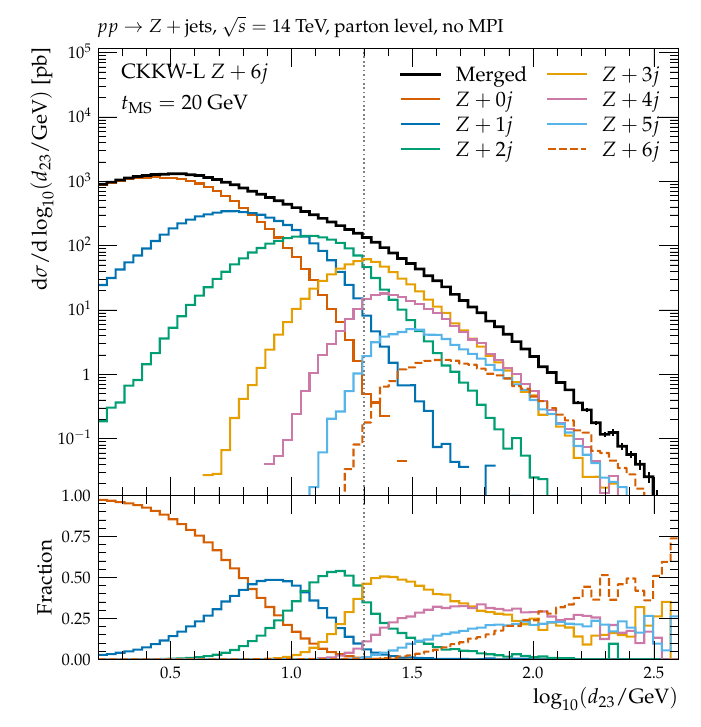}\\
  \includegraphics[width=0.49\textwidth]{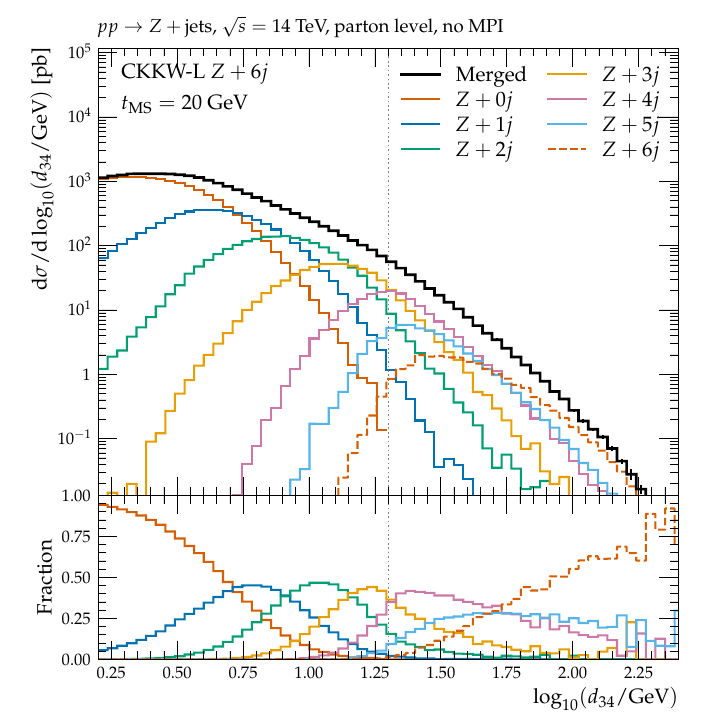}
  \includegraphics[width=0.49\textwidth]{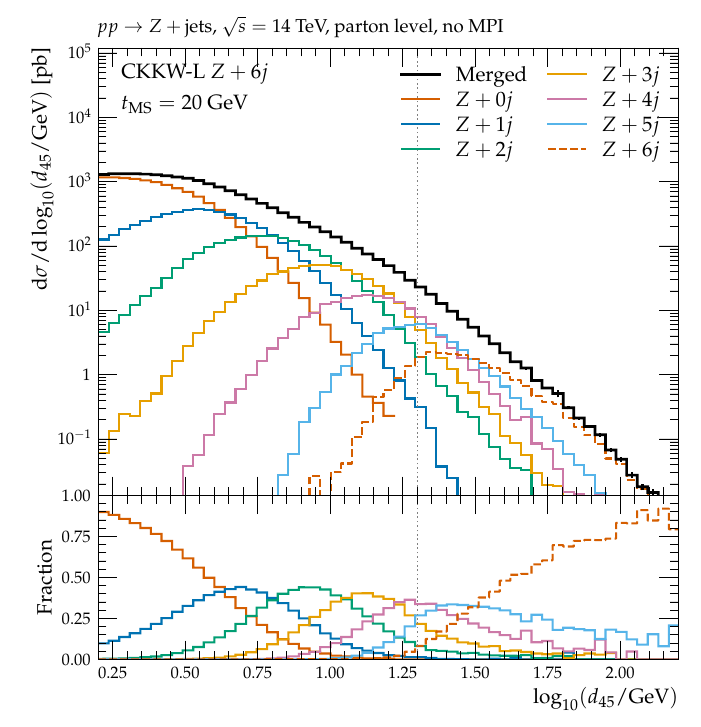}
  \caption{Merged predictions at parton level and without MPI of the two-jet (top left), three-jet (top right), four-jet (bottom left), and five-jet (bottom right) $k_\mathrm{T}$ splitting scales in the Drell-Yan process at $\sqrt{s}=14~\TeV$.
    The merging is performed using the CKKW-L algorithm using the $Z+\mathrm{jets}$ event files with up to six jets from \cite{Hoche:2019flt}.
    The relative contribution of the different multiplicities after merging is shown by the coloured lines.}
  \label{fig:mergingValidationAppendix}
\end{figure}

Figure \ref{fig:mergingValidationAppendix} contains merged results for the two-jet, three-jet, four-jet, and five-jet splitting scales in the $k_\mathrm{T}$ algorithm, not shown in the main text.

\section{Preliminary tune}
\label{sec:prelimTune}

\begin{longtable}{p{8cm}p{2cm}}
  \caption{Preliminary \apollo tune, based on the \vincia tune.}
  \label{tab:apolloTune}\\
  \hline\hline
  \multicolumn{2}{l}{Shower parameters (input, not tuned)} \\ \hline
  \texttt{TimeShower:pTmin}                     &  1.0 \\
  \texttt{TimeShower:alphaSorder}               &  2 \\
  \texttt{TimeShower:alphaSvalue}               &  0.118 \\
  \texttt{TimeShower:alphaSuseCMW}              &  on \\
  \texttt{SpaceShower:pT0Ref}                   &  0.0 \\
  \texttt{SpaceShower:pTmin}                    &  1.0 \\
  \texttt{SpaceShower:alphaSorder}              &  2 \\
  \texttt{SpaceShower:alphaSvalue}              &  0.118 \\
  \texttt{SpaceShower:alphaSuseCMW}             &  on \\ \hline\hline
  \multicolumn{2}{l}{Hadronisation parameters} \\ \hline
  \texttt{StringPT:sigma}                       &  \textbf{0.3371} \\
  \texttt{StringPT:enhancedFraction}            &  0.01 \\
  \texttt{StringPT:enhancedWidth}               &  2.0 \\
  \texttt{StringZ:aLund}                        &  \textbf{0.5925} \\
  \texttt{StringZ:bLund}                        &  \textbf{0.607} \\
  \texttt{StringZ:aExtraDiquark}                &  0.90 \\
  \texttt{StringZ:useOldAExtra}                 &  off \\
  \texttt{StringZ:rFactC}                       &  1.15 \\
  \texttt{StringZ:rFactB}                       &  0.85 \\
  \texttt{StringFlav:probStoUD}                 &  0.205 \\
  \texttt{StringFlav:mesonUDvector}             &  0.42 \\ 
  \texttt{StringFlav:mesonSvector}              &  0.53 \\
  \texttt{StringFlav:mesonCvector}              &  1.3 \\
  \texttt{StringFlav:mesonBvector}              &  2.2 \\
  \texttt{StringFlav:probQQtoQ}                 &  0.077 \\
  \texttt{StringFlav:probSQtoQQ}                &  1.0 \\ 
  \texttt{StringFlav:probQQ1toQQ0}              &  0.025 \\ 
  \texttt{StringFlav:etaSup}                    &  0.5 \\ 
  \texttt{StringFlav:etaPrimeSup}               &  0.1 \\ 
  \texttt{StringFlav:decupletSup}               &  1.0 \\ 
  \texttt{StringFlav:popcornSpair}              &  0.75 \\ 
  \texttt{StringFlav:popcornSmeson}             &  0.75 \\ \hline\hline
  \multicolumn{2}{l}{Primordial $k_\mathrm{T}$} \\ \hline
  \texttt{BeamRemnants:primordialKThard}        &  \textbf{1.8} \\ 
  \texttt{BeamRemnants:primordialKTsoft}        &  0.25 \\ \hline\hline
  \multicolumn{2}{l}{Multi-parton interactions.} \\ \hline
  \texttt{SigmaProcess:alphaSvalue}             &  0.118 \\
  \texttt{SigmaProcess:alphaSorder}             &  2 \\
  \texttt{MultiPartonInteractions:alphaSvalue}  &  0.118 \\
  \texttt{MultiPartonInteractions:alphaSorder}  &  2 \\
  \texttt{MultiPartonInteractions:pT0ref}       &  2.24 \\
  \texttt{MultiPartonInteractions:expPow}       &  1.75 \\
  \texttt{MultiPartonInteractions:ecmPow}       &  0.21 \\ \hline\hline
  \multicolumn{2}{l}{Colour reconnection} \\ \hline
  \texttt{ColourReconnection:reconnect}         &  true \\
  \texttt{ColourReconnection:range}             &  1.75 \\ \hline\hline
  \multicolumn{2}{l}{Diffraction (not handled yet)} \\ \hline
  \texttt{Diffraction:mMinPert}                 &  1000000.0 \\ \hline\hline
\end{longtable}


\bibliographystyle{JHEP}
\bibliography{main.bib}

\end{document}